\documentclass[lettersize,journal]{IEEEtran}
\usepackage{amsmath,amsfonts,amssymb}
\usepackage{algorithmic}
\usepackage{algorithm}
\usepackage{array}
\usepackage[caption=false,font=footnotesize]{subfig}
\usepackage{textcomp}
\usepackage{stfloats}
\usepackage{url}
\usepackage{verbatim}
\usepackage{graphicx}
\usepackage{cite}
\newtheorem{proposition}{Proposition}
\newtheorem{assumption}{Assumption}
\newtheorem{lemma}{Lemma}
\newtheorem{remark}{Remark}
\usepackage{hyperref}
\usepackage{xcolor}
\allowdisplaybreaks
\begin{document}

\title{Ambiguity Function Analysis of Clipped DCO-OFDM for Optical Wireless Integrated Sensing and Communication}

\author{Nam N. Luong, Chuyen T. Nguyen, and Thanh V. Pham, ~\IEEEmembership{Senior Member,~IEEE}
\thanks{ 
Nam N. Luong and Thanh V. Pham are with the Department of Mathematical and Systems Engineering, Shizuoka University, Shizuoka, Japan (email: luong.ngoc.nam.26@shizuoka.ac.jp,  pham.van.thanh@shizuoka.ac.jp). 

Chuyen T. Nguyen is with the School of Electrical and Electronic Engineering, Hanoi University of Science and Technology, Hanoi, Vietnam (email: chuyen.nguyenthanh@hust.edu.vn). 

}}

\maketitle

\begin{abstract}
This paper investigates the impact of double-sided clipping, arising from the limited dynamic range of optical sources, on the ranging capability of direct current-biased optical orthogonal frequency division multiplexing (DCO-OFDM) in optical integrated sensing and communication (O-ISAC). Although the impact of clipping on communication performance has been well studied, \textcolor{black}{its impact on ranging sidelobes remains unexplored}. \textcolor{black}{Since the random data symbols render the ambiguity function (AF) random,} we characterize the ranging performance through the mean squared AF, which, unlike the mean AF, captures the random sidelobes induced by the random data symbols. To this end, we employ the Bussgang decomposition to derive the mean AF and show that clipping cannot raise the normalized mean sidelobes. We then derive the AF variance, which consists of two components: one arising from the random data symbols and the other from clipping noise. Simulation results show that, without clipping, the sidelobes of constellations with independent in-phase and quadrature components depend only on their kurtosis and are lowest for 4-QAM. Clipping introduces an almost flat sidelobe floor and lowers the data-induced sidelobes relative to the main lobe due to the contribution of clipping noise to the main lobe. Consequently, it increases the total sidelobe-to-main-lobe power ratio for constellations with kurtosis below approximately 1.5, while slightly reducing it for those with higher kurtosis. As a result, 4-QAM is the most affected, degrading the resolution of closely spaced targets both on and off the delay grid.
\end{abstract}


\section{Introduction}
Integrated sensing and communication (ISAC) is one of the key technologies for sixth-generation (6G) mobile networks, enabling simultaneous sensing and data transmission over the same communication resources\cite{IMT-2030, ISAC_survey, Fanliu_survey,ChenchenJSAC}. 
In recent years, optical ISAC (O-ISAC) has emerged as a complementary technology to radio frequency (RF)-ISAC systems owing to the abundant and unlicensed optical spectrum and the high angular resolution offered by narrow optical beams \cite{ChenchenJSAC,YwenEADO, FSO_DCO_YWEN}. 

Modern communication systems widely employ orthogonal frequency division multiplexing (OFDM) due to its high spectral efficiency and robustness against frequency-selective fading \cite{OFDM_Banelli}. 
In \cite{CP_OFDM_fanliu}, the authors compared communication waveforms built on different orthonormal bases with random data symbols and proved that, under quadrature amplitude modulation (QAM) and phase shift keying (PSK) constellations, OFDM achieves the lowest expected ranging sidelobe level when a cyclic prefix (CP) is used, while being locally optimal when no CP is used. 

The sensing performance of a waveform is commonly evaluated through its ambiguity function (AF), which describes the matched-filter output as a function of delay and Doppler shift, and thus determines the range and velocity resolution as well as the sidelobes that may mask weak targets located in the vicinity of strong ones \cite{AFanalysisforOFDMradarsignal}. For OFDM radar with deterministic symbols, the AF exhibits a nearly thumbtack shape \cite{AFanalysisforOFDMradarsignal}. 
In ISAC, however, the transmit data symbols are random, making the AF a random function \textcolor{black}{whose sidelobes vary from frame to frame. Although these random sidelobes average out in the mean AF, they remain in the AF variance. Therefore, the ranging performance is characterized by the mean squared AF, i.e., the average power at the matched-filter output, which equals the sum of the squared mean AF and the AF variance \cite{CP_OFDM_fanliu, AFDM_JSAC}.} 

\textcolor{black}{In RF-ISAC, the mean squared AF has been analyzed for OFDM, affine frequency division multiplexing (AFDM), and orthogonal chirp-division multiplexing (OCDM) \cite{CP_OFDM_fanliu, AFanalysisofAFDMunderrandomISAC, AFDM_pulse, AFDM_JSAC}. These studies have shown that, regardless of the waveform, the sidelobe levels grow with the kurtosis of the constellation, i.e., the more the symbol amplitude fluctuates, the higher the sidelobes. Constellations with a low kurtosis, such as \textcolor{black}{PSK and low-order QAM}, are therefore preferable for sensing, whereas the Gaussian constellation, which maximizes the communication rate, has a high kurtosis of two. To balance the communication and sensing performance, previous works investigated the use of probabilistic constellation shaping (PCS), which adjusts the constellation kurtosis by changing the probabilities of the constellation points \cite{ReshapingISAC, ShapingforISACwithRandomwaveforms}}.

Unlike their RF counterparts, optical wireless communication systems widely employ intensity modulation and direct detection (IM/DD) due to its simplicity and low cost. IM/DD requires the transmitted signal to be real-valued and non-negative, leading to several optical OFDM variants such as DC-biased optical OFDM (DCO-OFDM) and asymmetrically clipped optical OFDM (ACO-OFDM) \cite{ComparionOpticalOFDM}. Both impose Hermitian symmetry on the subcarriers to ensure a real-valued time-domain signal. To generate a non-negative signal, ACO-OFDM modulates only the odd subcarriers and clips the negative part of the signal at zero, whereas DCO-OFDM adds a DC bias. 
In this work, we focus on DCO-OFDM because it offers higher spectral efficiency than ACO-OFDM, which modulates only half of the available subcarriers. Compared to their RF counterparts,  optical ISAC systems are subject to the following effects that influence their sensing performance. First, in DCO-OFDM, the waveform is clipped at lower and upper limits to fit within the limited dynamic range of the optical source, e.g., a light-emitting diode (LED) or a laser diode (LD). This clipping process introduces clipping distortion, whose impact on communication performance has been thoroughly investigated \cite{Dimitrov_clipping}, yet its effect on the statistical behavior of the AF remains unexplored. 
Second, Hermitian symmetry requires each pair of symbols on conjugate subcarriers to be complex conjugates of each other, thereby introducing statistical dependence between them \cite{Hylap}. 
Third, the DC component must be removed before performing range estimation \cite{ChenchenJSAC}. For sensing performance, our previous work \cite{WCNC_nam} showed that the clipping noise in optical OFDM ISAC also carries information about the target delay. However, it did not provide a detailed analysis of how clipping affects the sensing performance.

Most existing studies on O-ISAC have focused on system-level design and fundamental performance limits rather than waveform-level analysis. The authors in \cite{FSO_DCO_YWEN} considered a free-space optical (FSO) ISAC system based on DCO-OFDM. They derived the spectral efficiency and the Fisher information for range estimation in the presence of clipping noise, and jointly optimized the DC bias and the subcarrier power allocation for communication-centric and sensing-centric designs. The work in \cite{FundamentalPerformanceLimits} characterized the capacity-distortion tradeoff of a point-to-point O-ISAC system, developed distance estimators that approach the Bayesian Cram\'er--Rao bound, and adapted the deterministic-random tradeoff to the optical setting. In \cite{YwenEADO}, the authors proposed enhanced asymmetrically clipped DC-biased optical OFDM (EADO-OFDM) for O-ISAC and jointly optimized the power split, subcarrier assignment, and power allocation to balance the spectral efficiency and the Fisher information for range estimation. The study in \cite{ChenchenJSAC} experimentally demonstrated an optical system integrating communication, sensing, and power transfer, where DCO-OFDM is used for both communication and retroreflector-based ranging via time-domain cross-correlation. Experimental results showed that both an insufficient bias current, which causes clipping, and an excessive modulation amplitude, which drives the laser into its nonlinear region, degrade the communication and ranging performance. Meanwhile, the mean and the variance of the AF of DCO-OFDM under Hermitian symmetry were derived in \cite{Hylap} without consideration of clipping. To the best of our knowledge, how the double-sided clipping in DCO-OFDM affects the sidelobe structure of the AF, which determines the ability to resolve closely spaced targets, has not been analyzed.

The main contributions of the paper are summarized as follows.
\begin{itemize}
    \item We derive the mean and the variance of the AF of DCO-OFDM under double-sided clipping, which together characterize the mean squared AF. Specifically, we use the Bussgang decomposition \cite{Bussgang1952} and Price's theorem \cite{Price1958} to derive the mean AF in both integral form and as a Mehler series \cite{Mehler}. It is shown that clipping cannot raise the normalized sidelobes of the mean AF, implying any increase in the sidelobes must originate from the variance.
    
    The AF variance consists of two components, i.e., one arising from the random data symbols and the other from the clipping noise. For the former, we account for the dependence between conjugate subcarriers, \textcolor{black}{which was not fully considered in~\cite{Hylap}}. For the latter, we use a Gaussian approximation, whose accuracy is examined through fourth-order cumulants. For constellations with independent in-phase and quadrature components, we show that the data-induced sidelobes grow linearly with the kurtosis, which extends the RF results in \cite{CP_OFDM_fanliu, AFDM_JSAC} to Hermitian-symmetric signals. Hence, $4$-QAM yields the lowest sidelobes.
    \item Using a two-target sensing model with receiver noise, we show that clipping primarily degrades the resolution of closely spaced targets for low-kurtosis constellations. For example, the probability of correct ranging with $4$-QAM decreases from $0.98$ to $0.66$ for an on-grid weak target separated by four delay bins from a strong target, and from $0.88$ to $0.53$ for off-grid targets when using a Hann window. In contrast, the ranging performance for well-separated targets remains almost unaffected.
\end{itemize}

The remainder of the paper is organized as follows. Section~\ref{sec:system} describes the DCO-OFDM signal model with clipping and the sensing model. Section~\ref{sec:af} derives the mean and variance of the AF and analyzes how clipping affects its sidelobes. Section~\ref{sec:sim} presents the simulation results, and Section~\ref{sec:conclusion} concludes the paper.

\section{System Model}
\begin{figure}[!t]
\centering
\includegraphics[width=0.45\textwidth]{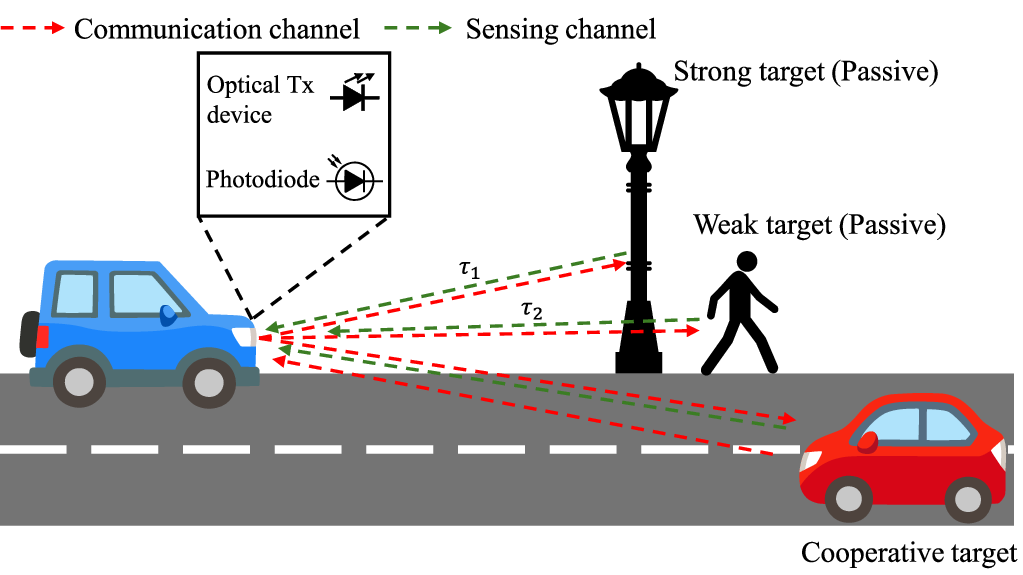}
\caption{Illustration of the considered O-ISAC system.}
\label{fig:system_model}
\end{figure}
\label{sec:system}
We consider a monostatic O-ISAC system, as illustrated in Fig.~\ref{fig:system_model}. A vehicle, equipped with an optical transmitter and a photodiode (PD), simultaneously transmits data to a cooperative target, e.g., another vehicle acting as the communication user, while sensing passive targets in its vicinity through optical echoes received by the PD. This work focuses on the case of two passive targets that are closely spaced in range but exhibit different reflected powers, such as a pedestrian standing next to a lamppost. In this scenario, the echo of the weak target may be masked by that of the stronger one, making detection challenging. 
\subsection{DCO-OFDM Signal Model}
This work considers DCO-OFDM  with $N$ subcarriers and a symbol duration of $T_s$, resulting in a subcarrier spacing of $\Delta f=1/T_s$. Denote $X_k$ and $X_k^*$ as the data symbol and its conjugate for the $k$-th subcarrier, respectively. To ensure a real-valued time-domain signal required by IM/DD, Hermitian symmetry is imposed on the input of the $N$-point inverse fast Fourier transform (IFFT), such that $X_0=X_{N/2}=0$ and $X_{N-k}=X_k^*$, $k=1,\dots, N/2-1$. 
Since $e^{j2\pi(N-k)\Delta f t}=e^{-j2\pi k\Delta f t}$ only at the sampling instants $t=nT_s/N$, the corresponding real-valued continuous-time signal is obtained by mapping the conjugate subcarrier $N-k$ to the negative frequency index $-k$. Accordingly, we define the set of active subcarriers as $\mathcal{A}=\mathcal{A}^+\cup\{-k:k\in\mathcal{A}^+\}$, where $\mathcal{A}^+=\{1,\dots,N/2-1\}$, with $X_{-k}=X_k^*$. The continuous-time OFDM signal before biasing is given by
\begin{align}
x(t)&=\sum_{k\in\mathcal{A}}X_ke^{j2\pi k\Delta ft}\,\text{rect}\bigg(\frac{t-T_s/2}{T_s}\bigg)\notag\\
&=2\sum_{k\in\mathcal{A}^+}\Re\big\{X_ke^{j2\pi k\Delta ft}\big\},\quad t\in[0,T_s),
\label{xt}
\end{align}
where $\text{rect}(\cdot)$ is the unit rectangular pulse. The resulting continuous-time signal is real-valued for every $t$ and coincides with the $N$-point IFFT output at $t=nT_s/N$. For sufficiently large $N$, the samples of $x(t)$ are well approximated as a zero-mean, stationary, real Gaussian process according to the central limit theorem \cite{Dimitrov_clipping}, with autocorrelation function
\begin{align}
R_{xx}(\tau)&=\mathbb{E}[x(t)x(t-\tau)]=2\sum_{k\in\mathcal{A}^+}\cos(2\pi k\Delta f\tau),
\label{Rxx}
\end{align}
and variance $\sigma_x^2=R_{xx}(0)=|\mathcal{A}|$ under the unit-power normalization. 

To generate a non-negative signal, a DC bias current $I_{\text{DC}}>0$ is added to $x(t)$. In practice, the optical source, e.g., an LED or an LD, operates within a finite linear range $[I_{\text{min}}, I_{\text{max}}]$, where $I_{\text{min}}$ and $I_{\text{max}}$ denote the lower and upper limits. To ensure that the DC-biased  signal remains within this dynamic range,  both bottom and top clipping are applied to $x(t)$, modeled by
\begin{align}
g(x(t))=\begin{cases}\xi_{\text{bottom}},&x(t)<\xi_{\text{bottom}},\\x(t),&\xi_{\text{bottom}}\leq x(t)\leq\xi_{\text{top}},\\\xi_{\text{top}},&x(t)>\xi_{\text{top}},\end{cases}
\label{clipping function}
\end{align}
where $\xi_{\text{bottom}}=I_{\text{min}}-I_{\text{DC}}$ and $\xi_{\text{top}}=I_{\text{max}}-I_{\text{DC}}$ denote the effective bottom and top clipping levels relative to the DC operating point. The transmitted signal is thus represented by $s_{\text{TX}}(t)=g(x(t))+I_{\text{DC}}$. By the Bussgang theorem \textcolor{black}{\cite{Bussgang1952, Dimitrov_clipping}}, the clipped signal can be decomposed as 
\begin{align}
g(x(t))=\zeta x(t)+z(t),
\end{align}
where $\zeta $ is the attenuation factor and $z(t)$ is the clipping noise, which is uncorrelated with $x(t)$ and non-Gaussian. Let $Q(\cdot)$ and $\phi(\cdot)$ denote the Q-function and the probability density function (PDF) of the standard Gaussian distribution. With the normalized clipping levels $\alpha=\xi_{\text{bottom}}/\sigma_x$ and $\beta=\xi_{\text{top}}/\sigma_x$, the attenuation factor is $\zeta =Q(\alpha)-Q(\beta)$. The mean of the clipping distortion is $\mathbb{E}[z(t)]=\mu_z=\sigma_x(\alpha(1-Q(\alpha))+\beta Q(\beta)+\phi(\alpha)-\phi(\beta))$ \cite{Dimitrov_clipping}, and its variance is denoted by $\sigma_z^2=\text{Var}[z(t)]$. As in  \cite{ChenchenJSAC}, \textcolor{black}{range estimation} is performed by time-domain cross-correlation after the removal of the DC component, which gives the zero-mean signal
\begin{align}
s(t)=s_{\text{TX}}(t)-\mathbb{E}[s_{\text{TX}}(t)]=\zeta x(t)+\tilde{z}(t),
\label{tdsignal}
\end{align}
where $\tilde{z}(t)=z(t)-\mu_z$ denotes the clipping noise after the clipping-induced DC component has been filtered out.

\subsection{Sensing Model}
\label{subsec:sensing}
As illustrated in Fig.~\ref{fig:system_model}, the echoes from the two passive targets are received by the PD. Let $\tau_1$ and $\tau_2$ denote their delays and $h_1$ and $h_2$ their channel gains, which include the path loss, the reflectivity of the target, and the responsivity of the PD. Since the reflected intensities add up under IM/DD, the received signal after removing the DC component is
\begin{align}
y(t)=h_1s(t-\tau_1)+h_2s(t-\tau_2)+w(t),
\label{rx}
\end{align}
where $w(t)$ is real white Gaussian noise with two-sided power spectral density $N_0/2$, which models the thermal noise and the shot noise induced by the ambient light. We define the signal-to-noise ratio (SNR) of the stronger echo as
\begin{align}
\text{SNR}=\frac{h_1^2\,\mathbb{E}[s^2(t)]}{N_0B},
\label{snr}
\end{align}
where $B=N\Delta f/2$ is the signal bandwidth and $\mathbb{E}[s^2(t)]=\zeta^2\sigma_x^2+\sigma_z^2$ is the power of the clipped signal.

The receiver correlates $y(t)$ with the transmitted waveform by applying the matched filter defined in \eqref{acf}, following the approach in \cite{ChenchenJSAC} and the analyses of random ISAC signals in \cite{CP_OFDM_fanliu, AFDM_JSAC}, which yields
\begin{align}
\mathcal{Y}(\tau)&=\int y(t)s(t-\tau)dt\notag \\&=h_1\mathcal{X}(\tau-\tau_1)+h_2\mathcal{X}(\tau-\tau_2)+\psi(\tau),
\label{mf}
\end{align}
where $\mathcal{X}(\cdot)$ is the aperiodic autocorrelation function of $s(t)$, which is analyzed in Section~\ref{sec:af}, and $\psi(\tau)=\int w(t)s(t-\tau)dt$. Given $s(t)$, $\psi(\tau)$ is a zero-mean Gaussian random variable with variance $\text{Var}[\psi(\tau)] = (N_0/2)\int s^2(t-\tau)dt\approx N_0T_s\mathbb{E}[s^2(t)]/2$. Normalizing this variance by the squared main lobe $h_1\mathbb{E}[\mathcal{X}(0)]=h_1T_s\mathbb{E}[s^2(t)]$ yields
\begin{align}
\frac{\text{Var}[\psi(\tau)]}{h_1^2\,\mathbb{E}^2[\mathcal{X}(0)]}=\frac{1}{N \times\text{SNR}},
\label{noise_mf}
\end{align}
i.e., the matched filter provides a processing gain of $N$. 

\textcolor{black}{We assume that the stronger target has been detected and set $\tau_1=0$. The weaker target is located $n_2$ delay bins away, i.e., $\tau_2=n_2T_s/N$, and the power ratio of the two echoes is $\rho=h_2^2/h_1^2<1$. Both targets thus lie on the delay grid, and off-grid targets are considered in Section~\ref{sec:sim}.} The delay of the weaker target is estimated by searching the matched-filter output over a window $\mathcal{W}$ of delay bins that excludes the main lobe of the stronger target,
\begin{align}
\hat{n}_2=\arg\max_{n\in\mathcal{W}}\big|\mathcal{Y}(nT_s/N)\big|,
\label{est}
\end{align}
and we use the probability of correct ranging $P_{\text{c}}=\Pr(\hat{n}_2=n_2)$ as the metric. \textcolor{black}{Integrating $L$ independent OFDM symbols in practical systems is approximately equivalent to replacing $\rho$ by $L \rho$. Therefore, without loss of generality, the performance in the case of one OFDM symbol is studied in this work. With a CP, a reciprocal filter \cite{Sturm_Wiesbeck, WCNC_nam} could remove the data-induced sidelobes, but it enhances the noise on weak subcarriers and is not considered in this work.}

\section{AF Analysis of DCO-OFDM}
\label{sec:af}
\subsection{Preliminaries and Assumptions}
\label{subsec:prelim}
We evaluate the sensing performance of DCO-OFDM using the AF of the waveform $s(t)$ in \eqref{tdsignal}, which quantifies the ability of the waveform to resolve time delays while suppressing range ambiguities \cite{AFDM_JSAC}. In IM/DD systems, the Doppler shift of the intensity envelope is negligible over the duration of one OFDM symbol. We therefore focus on ranging as in \cite{YwenEADO} and omit the Doppler dimension from the AF analysis. Accordingly, the AF reduces to its zero-Doppler slice, which corresponds to the aperiodic autocorrelation of $s(t)$ and is given as
\begin{align}
\mathcal{X}(\tau,0)=\int_{T_{\text{min}}}^{T_{\text{max}}}s(t)s^*(t-\tau)dt=\int_{T_{\text{min}}}^{T_{\text{max}}}s(t)s(t-\tau)dt.
\label{acf}
\end{align}
Here, $s(t)=s^*(t)$ since the time-domain DCO-OFDM signal is real-valued, and $\tau\in[-T_s,T_s]$ denotes the delay. For brevity, $\mathcal{X}(\tau,0)$ is written as $\mathcal{X}(\tau)$ in the following. We denote $T_{\text{min}}=\max(0,\tau)$, $T_{\text{max}}=\min(T_s, T_s+\tau)$ as the start and the end points of the interval over which $s(t)$ and $s(t-\tau)$ overlap. Accordingly, let $T_{\text{diff}}=T_{\text{max}}-T_{\text{min}}=T_s-|\tau|$ be the duration of the overlap interval.

Since the ISAC waveform carries a random data payload, $\mathcal{X}(\tau)$ is a random function, and reliable ranging requires $|\mathcal{X}(\tau)|^2$ to be sharply peaked at the true delay relative to its sidelobes. We therefore characterize the AF through the mean squared AF, i.e., $\mathbb{E}[|\mathcal{X}(\tau)|^2]=|\mathbb{E}[\mathcal{X}(\tau)]|^2+\text{Var}[\mathcal{X}(\tau)]$ \cite{CP_OFDM_fanliu}.
In prior RF-OFDM-based ISAC studies, the subcarriers are commonly modeled as statistically independent \cite{AFDM_JSAC,ReshapingISAC}. However, in DCO-OFDM, the Hermitian symmetry imposed for IM/DD couples each subcarrier with its conjugate counterpart, and hence this independence no longer holds over the entire subcarrier set \cite{Hylap}. Therefore, before proceeding with the statistical analysis of the AF, we adopt the following assumptions.

\begin{assumption}[Constellation Statistics]
\label{Assumption 1}
For the independent subcarriers $k\in\mathcal{A}^+$, the data symbols $X_k$ are drawn from a constellation set satisfying:
\begin{align}
&\mathbb{E}[X_k]=0,\quad \mathbb{E}[X_k^2]=0,\quad \mathbb{E}[|X_k|^2]=1,\quad \notag \\&\mathbb{E}[|X_k|^4]=\kappa < \infty,\quad \mathbb{E}[X_k^4]=\mu_4\in\mathbb{R},
\end{align}
and all moments $\mathbb{E}[X_k^{p}(X_k^*)^{q}]$ of order $p+q\leq4$ with $p-q\notin\{0,\pm4\}$ vanish, e.g., $\mathbb{E}[X_k^3]=\mathbb{E}[|X_k|^2X_k]=\mathbb{E}[|X_k|^2X_k^2]=0$. This holds for constellations with $\pi/2$ rotational symmetry in their standard orientation, e.g., square $M$-QAM and $M$-PSK ($M\geq 4$), and, following \cite{CP_OFDM_fanliu}, we refer to $\kappa$ as the kurtosis of the unit-power constellation. For square $M$-QAM with independent in-phase and quadrature components, $\mu_4=\kappa-2$, e.g., $(\kappa,\mu_4)=(1,-1)$, $(1.32,-0.68)$, $(1.38,-0.62)$ for $4$-, $16$-, $64$-QAM, while $\mu_4=0$ for $M$-PSK with $M\geq 8$.
\end{assumption}

\begin{assumption}[Subcarrier Dependence]
\label{Assumption 2}
Note that $X_k=0$ for $k \notin \mathcal{A}$. For $k\in \mathcal{A} \setminus \mathcal{A}^+$, the symbols are defined by the Hermitian symmetry $X_{-k}=X_k^*$. Consequently, statistical independence applies strictly to the indices in $\mathcal{A}^+$, and the random variables $X_k$ and $X_{-k}$ are dependent since they are complex conjugates \cite{Hylap}. Therefore, whenever an index pair $(k,\ell)$ jointly appears in a sum or a product during the expectation evaluation, the following cases must be distinguished:
\begin{itemize}
    \item $\ell=k$ (identical),     
    \item $k,\ell \in \mathcal{A}^+$ with $k \neq \ell$ (independent),
    \item $k \in \mathcal{A}^+, \ell=-k$ (conjugate pair, dependent),
    \item $k\in \mathcal{A}^+, \ell\in \mathcal{A} \setminus (\mathcal{A}^+ \cup \{-k\})$ (independent).
\end{itemize}
\end{assumption}

\begin{assumption}[Gaussian Approximation]
\label{Assumption 3}
For any $t_1$, $t_2$ and $\tau$, the samples $\big(x(t_1),x(t_1-\tau),x(t_2),x(t_2-\tau)\big)$ are jointly Gaussian with zero mean and covariances given by $R_{xx}(\cdot)$ in \eqref{Rxx}.
\end{assumption}

Assumptions~\ref{Assumption 1} and \ref{Assumption 2} hold exactly for the considered constellations, whereas Assumption~\ref{Assumption 3} is only used for the terms involving the clipping noise, for which a direct evaluation over the discrete constellation is intractable and Bussgang's, Price's and Stein's results require joint Gaussianity. The accuracy of Assumption~\ref{Assumption 3} is analyzed in Appendix~\ref{appendix nonGaussian}.

Substituting \eqref{tdsignal} into \eqref{acf} yields the AF of the DCO-OFDM waveform, which can be expanded as
\begin{align}
\mathcal{X}(\tau)
=\zeta ^2\mathcal{X}_{xx}(\tau)+\zeta \mathcal{X}_{x\tilde{z}}(\tau)+\zeta \mathcal{X}_{\tilde{z}x}(\tau)+\mathcal{X}_{\tilde{z}\tilde{z}}(\tau),
\end{align}
where $\mathcal{X}_{xx}(\tau)$, $\mathcal{X}_{x\tilde{z}}(\tau)$, $\mathcal{X}_{\tilde{z}x}(\tau)$, and $\mathcal{X}_{\tilde{z}\tilde{z}}(\tau)$ denote, respectively, the autocorrelation of the unclipped OFDM signal, the two cross-correlations between the signal and the zero-mean clipping noise, and the autocorrelation of the clipping noise. Furthermore, by the Bussgang decomposition, $x(t)$ and $\tilde{z}(t)$ are uncorrelated \cite{Dimitrov_clipping}, implying that the cross-terms $\mathcal{X}_{x\tilde{z}}(\tau)$ and $\mathcal{X}_{\tilde{z}x}(\tau)$ vanish in expectation, as detailed in the subsequent analysis.
\subsection{Mean of the AF}
\label{subsec:mean}
We first derive the mean of the AF, which describes the main lobe and the deterministic sidelobes.
\begin{proposition}
\label{proposition 1}
Under Assumptions~\ref{Assumption 1}--\ref{Assumption 3}, the mean of the AF of the DCO-OFDM signal is given by
\begin{align}
\mathbb{E}[\mathcal{X}(\tau)]&=T_{\text{diff}}\Big(\zeta ^2\sum_{k\in\mathcal{A}}e^{j2\pi k \Delta f \tau}+R_{zz}(\tau)-\mu_z^2\Big)\notag\\
&=T_{\text{diff}}\Big(\zeta ^2R_{xx}(\tau)+\mathcal{I}\big(R_{xx}(\tau)\big)\Big),
\label{mean}
\end{align}
where $R_{zz}(\tau)$ denotes the autocorrelation function of the clipping distortion, and
\begin{align}
\mathcal{I}(r)&=\int_0^r(r-q)\big[p_q(\xi_{\text{bottom}},\xi_{\text{bottom}})-2p_q(\xi_{\text{bottom}},\xi_{\text{top}})\notag\\
&\quad+p_q(\xi_{\text{top}},\xi_{\text{top}})\big]dq,
\label{Ir}
\end{align}
in which
\begin{align}
p_q(u,v)=\frac{1}{2\pi\sqrt{\sigma_x^4-q^2}}\exp\Big(-\frac{\sigma_x^2(u^2+v^2)-2quv}{2(\sigma_x^4-q^2)}\Big)
\label{pq}
\end{align}
is the joint PDF of two zero-mean Gaussian variables with variance $\sigma_x^2$ and covariance $q$. Hence, $\mathbb{E}[\mathcal{X}(\tau)]$ equals $T_{\text{diff}}$ times the autocorrelation of $s(t)$. From this result, the main lobe at $\tau=0$ is contributed by both the OFDM signal and the clipping noise. When $\tau=0$, i.e., $r=\sigma_x^2$, the clipping noise contribution is $\mathcal{I}(\sigma_x^2)=R_{zz}(0)-\mu_z^2=\text{Var}[z(t)]=\sigma_z^2>0$. The detailed derivation is provided in Appendix~\ref{Proof of proposition 1}.
\end{proposition}
 \begin{remark}[Series form of $\mathcal{I}(r)$]
\label{remark mehler}
\begin{figure}[t]
\centering
\includegraphics[width=0.4\textwidth]{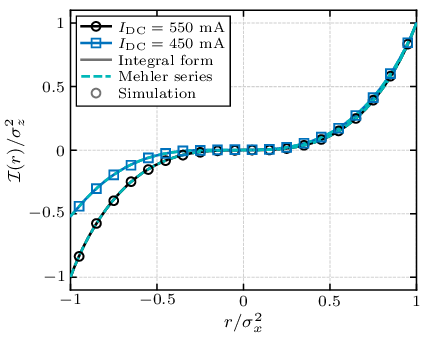}
\caption{Integral form \eqref{Ir} and the Mehler series \eqref{mehler} of $\mathcal{I}(r)$.}
\label{fig:Ir}
\end{figure}
\textcolor{black}{Recall from Appendix~\ref{Proof of proposition 1} that $\mathcal{I}(r)=\mathbb{E}[\tilde{z}(x(t))\tilde{z}(x(t-\tau))]$, where $r$ is the covariance of $x(t)$ and $x(t-\tau)$ and $\tilde{z}(x)=g(x)-{\zeta}x-\mu_z$. Applying Mehler's expansion \cite{Mehler} to $p_r(u,v)$ in \eqref{pq} gives
\begin{align}
\mathcal{I}(r)=\sum_{n=0}^{\infty}\frac{\gamma_n^2}{n!}r^n=\frac{\gamma_2^2}{2}r^2+\mathcal{O}(r^3),
\label{mehler}
\end{align}
where $\gamma_n=\mathbb{E}[\tilde{z}^{(n)}(x)]$, $\tilde{z}^{(n)}$ denotes the $n$-th derivative of $\tilde{z}(x)$, and \textcolor{black}{$a=\mathcal{O}(b)$ means that $|a/b|$} remains bounded as $r\to0$ here and as $N\to\infty$ in Appendix~\ref{appendix nonGaussian}. The first two terms of the series are zero, since $\gamma_0=\mathbb{E}[\tilde{z}(x)]=0$ and $\gamma_1=\mathbb{E}[g'(x)]-{\zeta}=0$. For $n\geq2$, $\gamma_n$ is given by}
\begin{align}
\gamma_n=\frac{\text{He}_{n-2}(\alpha)\phi(\alpha)-\text{He}_{n-2}(\beta)\phi(\beta)}{\sigma_x^{n-1}},
\label{gamma_n}
\end{align}
where $\text{He}_m(\cdot)$ denotes the $m$-th probabilists' Hermite polynomial \cite{Mehler}.

\textcolor{black}{The series representation in \eqref{mehler} shows how the contribution of the clipping noise to the mean AF varies with the correlation between the signal and its delayed copy. Since the first two terms of the series are zero, this contribution decays at least as fast as $R_{xx}^2(\tau)$, whereas the contribution of the signal in \eqref{mean} is proportional to $R_{xx}(\tau)$. Consequently, the clipping noise contributes mainly to the main lobe, where the correlation is the highest, and only marginally to the sidelobes, where the correlation is low.} \textcolor{black}{Moreover, since all coefficients in \eqref{mehler} are non-negative, $\mathcal{I}(r)$ is non-negative, increasing and convex on $[0,\sigma_x^2]$, and hence $|\mathcal{I}(r)|\leq\mathcal{I}(|r|)\leq\sigma_z^2|r|/\sigma_x^2$.} Substituting this bound into \eqref{mean} and using $\mathbb{E}[\mathcal{X}(0)]=T_s({\zeta}^2\sigma_x^2+\sigma_z^2)$ yields
\begin{align}
\frac{|\mathbb{E}[\mathcal{X}(\tau)]|}{\mathbb{E}[\mathcal{X}(0)]}\leq\frac{T_{\text{diff}}|R_{xx}(\tau)|}{T_s\sigma_x^2}=\frac{|\mathbb{E}[\mathcal{X}_{xx}(\tau)]|}{\mathbb{E}[\mathcal{X}_{xx}(0)]},
\end{align}
i.e., clipping cannot increase the normalized mean AF. \textcolor{black}{In the sidelobe region, \textcolor{black}{i.e., $|\tau|\geq T_s/N$,} where $\mathcal{I}(R_{xx}(\tau))$ is negligible,} the normalized mean sidelobes are scaled by $\eta=\text{SDR}/(1+\text{SDR})$, where $\text{SDR}={\zeta}^2\sigma_x^2/\sigma_z^2$ is the signal-to-clipping-distortion ratio.

Fig.~\ref{fig:Ir} compares the integral \eqref{Ir} with its series form \eqref{mehler} for $I_{\text{min}}=100$~mA, $I_{\text{max}}=1000$~mA, and $\sigma_x=350$~mA. The bias current $I_{\text{DC}}$ is set to  $550$~mA and $450$~mA, which correspond to symmetric and asymmetric clipping, respectively. 
In this simulation, the first $150$ terms of the series are used, and excellent agreement between the integral form and its series representation is observed.
\end{remark}

\subsection{Variance of the AF} 
\label{subsec:var} 
Since the four components in the AF expansion are correlated through the common data symbols and the clipping nonlinearity, the AF variance decomposes as
\begin{align}
\text{Var}[\mathcal{X}(\tau)] &= \zeta ^4\text{Var}[\mathcal{X}_{xx}] + \zeta ^2\text{Var}[\mathcal{X}_{x\tilde{z}}+\mathcal{X}_{\tilde{z}x}] \notag\\
&\quad+ \text{Var}[\mathcal{X}_{\tilde{z}\tilde{z}}]+ 2\zeta ^3\text{Cov}(\mathcal{X}_{xx}, \mathcal{X}_{x\tilde{z}}+\mathcal{X}_{\tilde{z}x}) \notag\\
&\quad+ 2\zeta ^2\text{Cov}(\mathcal{X}_{xx}, \mathcal{X}_{\tilde{z}\tilde{z}}) \notag\\
&\quad+ 2\zeta \,\text{Cov}(\mathcal{X}_{x\tilde{z}}+\mathcal{X}_{\tilde{z}x}, \mathcal{X}_{\tilde{z}\tilde{z}}).
\label{Var[X]}
\end{align}
For notational convenience, in the following, we let $x_1=x(t_1)$, $x_2=x(t_1-\tau)$, $x_3=x(t_2)$, $x_4=x(t_2-\tau)$, $\tilde{z}_i=\tilde{z}(x_i)$, $R_{ij}=\mathbb{E}[x_ix_j]$, and $\Delta t=t_1-t_2$, and hence $R_{12}=R_{34}=R_{xx}(\tau)$, $R_{13}=R_{24}=R_{xx}(\Delta t)$, $R_{14}=R_{xx}(\Delta t+\tau)$ and $R_{23}=R_{xx}(\Delta t-\tau)$. 

\begin{proposition}
\label{proposition 2}
Under Assumptions~\ref{Assumption 1}--\ref{Assumption 3}, the three covariance terms in \eqref{Var[X]} are given by
\begin{align}
&\text{Cov}(\mathcal{X}_{xx}, \mathcal{X}_{x\tilde{z}}+\mathcal{X}_{\tilde{z}x}) = \frac{2R_{xx}(\tau)}{\sigma_x^2}(\alpha\phi(\alpha)-\beta\phi(\beta)) \notag\\
&\quad \times \int_{-T_{\text{diff}}}^{T_{\text{diff}}}(T_{\text{diff}}-|\Delta t|)R_{xx}(\Delta t+\tau)R_{xx}(\Delta t)\,d\Delta t, \label{cov1}\\
&\text{Cov}(\mathcal{X}_{xx}, \mathcal{X}_{\tilde{z}\tilde{z}}) \notag\\& \quad = \int_{-T_{\text{diff}}}^{T_{\text{diff}}}(T_{\text{diff}}-|\Delta t|)(R_{xx}(\Delta t)\big[R_{xx}(\Delta t-\tau) \notag\\
&\quad + R_{xx}(\Delta t+\tau)\big]\mathbb{E}[\tilde{z}_3''\tilde{z}_4] \notag\\ &\quad + \big[R_{xx}^2(\Delta t) + R_{xx}(\Delta t+\tau)R_{xx}(\Delta t-\tau)\big] \mathbb{E}[\tilde{z}_3'\tilde{z}_4'])d\Delta t, \label{cov2}\\
&\text{Cov}(\mathcal{X}_{x\tilde{z}}+\mathcal{X}_{\tilde{z}x}, \mathcal{X}_{\tilde{z}\tilde{z}}) \notag\\ &\quad= 2\int_{-T_{\text{diff}}}^{T_{\text{diff}}}(T_{\text{diff}}-|\Delta t|)(R_{xx}(\tau)\mathbb{E}[\tilde{z}_2'\tilde{z}_3\tilde{z}_4] \notag\\
&\quad + R_{xx}(\Delta t)\mathbb{E}[\tilde{z}_2\tilde{z}_3'\tilde{z}_4] + R_{xx}(\Delta t+\tau)\mathbb{E}[\tilde{z}_2\tilde{z}_3\tilde{z}_4'])d\Delta t, \label{cov3}
\end{align}
where $\mathbb{E}[\tilde{z}_3'\tilde{z}_4']=\mathcal{I}'(r)$ and $\mathbb{E}[\tilde{z}_3''\tilde{z}_4]$ are given in Appendix~\ref{Proof of proposition 2}, evaluated at $r=R_{34}=R_{xx}(\tau)$, and hence do not depend on $\Delta t$.
The third-order moments $\mathbb{E}[\tilde{z}_2'\tilde{z}_3\tilde{z}_4]$, $\mathbb{E}[\tilde{z}_2\tilde{z}_3'\tilde{z}_4]$, $\mathbb{E}[\tilde{z}_2\tilde{z}_3\tilde{z}_4']$ are given in integral form in Appendix~\ref{Proof of proposition 2}.
\end{proposition}

\begin{proposition}
\label{proposition 3}
Under Assumptions~\ref{Assumption 1} and \ref{Assumption 2}, $\text{Var}[\mathcal{X}_{xx}]$ is given by \eqref{varxx}, and, under Assumption~\ref{Assumption 3}, the two remaining variance terms are given by \eqref{varxz} and \eqref{varzz}
\begin{align}
&\text{Var}[\mathcal{X}_{xx}] = 4T_{\text{diff}}^2(\kappa-1)\sum_{k\in\mathcal{A}^+}\cos^2(2\pi k\Delta f\tau) \notag\\
&\quad + T_{\text{diff}}^2\sum_{k\in\mathcal{A}}\sum_{\substack{\ell\in\mathcal{A}\\ \ell\neq k,\,\ell\neq -k}}\text{sinc}^2((k-\ell)\Delta fT_{\text{diff}}) \notag\\
&\qquad\qquad\times\big(1+\cos(2\pi(k+\ell)\Delta f\tau)\big) \notag\\
&\quad + (\kappa+\mu_4) T_{\text{diff}}^2\sum_{k\in\mathcal{A}}\text{sinc}^2(2k\Delta fT_{\text{diff}}), \label{varxx}\\
&\text{Var}[\mathcal{X}_{x\tilde{z}}+\mathcal{X}_{\tilde{z}x}] = 2\int_{-T_{\text{diff}}}^{T_{\text{diff}}}(T_{\text{diff}}-|\Delta t|) \notag\\
&\quad\times\Big(R_{xx}(\Delta t)\mathbb{E}[\tilde{z}_2\tilde{z}_4] + R_{xx}(\tau)\big[R_{xx}(\Delta t-\tau) \notag\\
&\quad + R_{xx}(\Delta t+\tau)\big]\mathbb{E}[\tilde{z}_2''\tilde{z}_4] + \big[R_{xx}^2(\tau) \notag\\
&\quad + R_{xx}(\Delta t+\tau)R_{xx}(\Delta t-\tau)\big]\mathbb{E}[\tilde{z}_2'\tilde{z}_4'] \notag\\
&\quad + R_{xx}(\Delta t+\tau)\mathbb{E}[\tilde{z}_2\tilde{z}_3] + 2R_{xx}(\tau)R_{xx}(\Delta t)\mathbb{E}[\tilde{z}_2''\tilde{z}_3] \notag\\
&\quad + \big[R_{xx}^2(\tau)+R_{xx}^2(\Delta t)\big]\mathbb{E}[\tilde{z}_2'\tilde{z}_3']\Big)d\Delta t, \label{varxz}\\
&\text{Var}[\mathcal{X}_{\tilde{z}\tilde{z}}] = \int_{-T_{\text{diff}}}^{T_{\text{diff}}}(T_{\text{diff}}-|\Delta t|) \notag\\
&\quad\times\Big(\mathbb{E}[\tilde{z}_1\tilde{z}_2\tilde{z}_3\tilde{z}_4]-\mathcal{I}^2\big(R_{xx}(\tau)\big)\Big)d\Delta t, \label{varzz}
\end{align}
where $\text{sinc}(x)=\sin(\pi x)/(\pi x)$, $\mathbb{E}[\tilde{z}_2\tilde{z}_4]=\mathcal{I}(R_{xx}(\Delta t))$ and $\mathbb{E}[\tilde{z}_2\tilde{z}_3]=\mathcal{I}(R_{xx}(\Delta t-\tau))$. The moments $\mathbb{E}[\tilde{z}_2''\tilde{z}_4]$, $\mathbb{E}[\tilde{z}_2'\tilde{z}_4']$ and $\mathbb{E}[\tilde{z}_2''\tilde{z}_3]$, $\mathbb{E}[\tilde{z}_2'\tilde{z}_3']$ are the ones given in Appendix~\ref{Proof of proposition 2}, evaluated at $r=R_{xx}(\Delta t)$ and $r=R_{xx}(\Delta t-\tau)$, respectively, while the fourth-order moment $\mathbb{E}[\tilde{z}_1\tilde{z}_2\tilde{z}_3\tilde{z}_4]$ is given in Appendix~\ref{Proof of proposition 3}.
\end{proposition}

Unlike the remaining terms, \eqref{varxx} does not rely on Assumption~\ref{Assumption 3} and holds for any constellation satisfying Assumption~\ref{Assumption 1}. It is obtained as in \cite{Hylap}, except for its last term, which stems from the conjugate pairs $(X_k,X_{-k})$, whose two non-vanishing pairings contribute $\mathbb{E}[|X_k|^4]=\kappa$ and $\mathbb{E}[X_k^4]=\mu_4$, respectively. In \cite{Hylap}, only the former is taken into account, and hence the weight of the last term is $\kappa$ instead of $\kappa+\mu_4$. For square QAM, writing $X_k=a+jb$ with independent and identically distributed $a$ and $b$, $\mathbb{E}[a^2]=1/2$, gives $\kappa=2\mathbb{E}[a^4]+1/2$ and $\mu_4=2\mathbb{E}[a^4]-3/2$, i.e., $\mu_4=\kappa-2$, and hence the weight becomes $2(\kappa-1)$, which vanishes for $4$-QAM since $X_k^4=-1=-|X_k|^4$. The remaining variance and covariance terms are caused by the clipping distortion. \textcolor{black}{Without clipping, i.e., $\alpha\to-\infty$ and $\beta\to\infty$, we have $\zeta=1$ and $\tilde{z}(t)=0$, and hence $\text{Var}[\mathcal{X}(\tau)]$ reduces to $\text{Var}[\mathcal{X}_{xx}]$.}
\subsection{Some Remarks on the Mean Squared AF}
\label{subsec:msq}
Substituting the mean in \eqref{mean} and the variance in \eqref{Var[X]}, the mean squared AF is obtained as
\begin{align}
\mathbb{E}[|\mathcal{X}(\tau)|^2]&=T_{\text{diff}}^2\Big(\zeta ^2R_{xx}(\tau)+\mathcal{I}\big(R_{xx}(\tau)\big)\Big)^2 +\text{Var}[\mathcal{X}(\tau)].
\label{msq_exact}
\end{align}

\begin{remark}[Delays with a deterministic AF]
\label{remark deterministic}
At $\tau=0$ and $\tau=\pm T_s/2$, \eqref{varxx} reduces to
\begin{align}
\text{Var}[\mathcal{X}_{xx}(0)]&=2(\kappa-1)|\mathcal{A}|T_s^2,\notag\\
\text{Var}[\mathcal{X}_{xx}(\pm T_s/2)]&=(\kappa-1)|\mathcal{A}|T_s^2/2,
\label{var_det}
\end{align}
since all sinc terms vanish at $\tau=0$, while at $\tau=\pm T_s/2$ we have $\text{sinc}((k-\ell)/2)=0$ for even $k-\ell\neq0$, $1+\cos(\pi(k+\ell))=0$ for odd $k-\ell$, and $\text{sinc}(k)=0$. Hence, for constant-modulus constellations, $\mathcal{X}_{xx}(\tau)$ is deterministic at these delays, the main lobe does not fluctuate, and since $|\mathbb{E}[\mathcal{X}_{xx}(\pm T_s/2)]|^2/\mathbb{E}^2[\mathcal{X}_{xx}(0)]\leq1/|\mathcal{A}|^2$, the unclipped AF exhibits deep notches at $\tau=\pm T_s/2$. With clipping, these notches are filled by the clipping-induced terms, e.g., $\zeta ^2\text{Var}[\mathcal{X}_{x\tilde{z}}+\mathcal{X}_{\tilde{z}x}]$, and hence their depth directly reflects the clipping distortion.
\end{remark}

\begin{remark}[Dominant terms of the mean squared AF]
\label{remark dominant}
In the sidelobe region, \eqref{cov1} and \eqref{cov2} are negligible, since \eqref{cov1} is proportional to $R_{xx}(\tau)$ and the moments in \eqref{cov2} are $\mathcal{O}(R_{xx}(\tau))$ as shown in Appendix~\ref{Proof of proposition 2}, whereas $\text{Var}[\mathcal{X}_{\tilde{z}\tilde{z}}]$ and \eqref{cov3} are of higher order in $1/\text{SDR}$ than $\zeta ^2\text{Var}[\mathcal{X}_{x\tilde{z}}+\mathcal{X}_{\tilde{z}x}]$. In the main lobe, the variance is negligible compared with the squared mean, e.g., $\zeta ^4\text{Var}[\mathcal{X}_{xx}(0)]/\mathbb{E}^2[\mathcal{X}(0)]\leq2(\kappa-1)/|\mathcal{A}|$ by \eqref{var_det}. Hence, for all $\tau$, \eqref{msq_exact} reduces to
\begin{align}
\mathbb{E}[|\mathcal{X}(\tau)|^2]&\approx T_{\text{diff}}^2\Big(\zeta ^2R_{xx}(\tau)+\mathcal{I}\big(R_{xx}(\tau)\big)\Big)^2\notag\\
&\quad+\zeta ^4\text{Var}[\mathcal{X}_{xx}]+\zeta ^2\text{Var}[\mathcal{X}_{x\tilde{z}}+\mathcal{X}_{\tilde{z}x}].
\label{msq_approx}
\end{align}
\end{remark}

\begin{remark}[Constellation and clipping noise]
\label{remark constellation}

\emph{Without clipping}, only the first and the last terms of \eqref{varxx} depend on the constellation, through their weights $\kappa-1$ and $\kappa+\mu_4$, respectively, whereas the second term is the same for all constellations. Both weights vanish only for $4$-QAM, which therefore minimizes $\text{Var}[\mathcal{X}_{xx}(\tau)]$ at every $\tau$. Moreover, for any constellation with independent and identically distributed in-phase and quadrature components, e.g., square QAM and its Maxwell--Boltzmann shaped versions, $\mu_4=\kappa-2$. Therefore, \eqref{varxx} becomes
\begin{align}
&\text{Var}[\mathcal{X}_{xx}]=\text{Var}[\mathcal{X}_{xx}]_{4\text{-QAM}}\notag\\
&\quad+(\kappa-1)\big(\text{Var}[\mathcal{X}_{xx}]_{\text{Gauss}}-\text{Var}[\mathcal{X}_{xx}]_{4\text{-QAM}}\big),
\label{interp}
\end{align}
i.e., such constellations affect the mean squared AF only through $\kappa$, and linearly.

\emph{With clipping}, the sidelobes induced by clipping noise are nearly identical across constellations, since \(x(t)\) is approximately Gaussian regardless of the constellation (see Appendix~\ref{appendix nonGaussian}). However, their impact on sensing performance depends on the constellation. For constellations with low data-induced sidelobes, such as \(4\)-QAM, the clipping-noise-induced sidelobes become noticeable. In contrast, for constellations with high data-induced sidelobes, such as \(64\)-QAM, they are masked by the data-induced sidelobes.

Similar to the expectation of the integrated sidelobe level in \cite{CP_OFDM_fanliu}, we use the normalized integrated sidelobe level (NISL)
\begin{align}
\text{NISL}=\sum_{n\neq0}\frac{\mathbb{E}[|\mathcal{X}(nT_s/N)|^2]}{\mathbb{E}[|\mathcal{X}(0)|^2]},\quad n=\pm1,\dots,\pm(N-1),
\label{nisl}
\end{align}
and denote by $\text{NISL}_0$ its value without clipping, i.e., $\text{NISL}_0\approx\sum_{n\neq0}\text{Var}[\mathcal{X}_{xx}(nT_s/N)]/(T_s^2\sigma_x^4)$. The change of the NISL caused by clipping is obtained in three steps. First, at the delays $nT_s/N$, the squared mean in \eqref{msq_approx} is of relative order $1/|\mathcal{A}|$ and is neglected, while, in the main lobe, $\mathbb{E}[|\mathcal{X}(0)|^2]\approx\mathbb{E}^2[\mathcal{X}(0)]=T_s^2(\zeta ^2\sigma_x^2+\sigma_z^2)^2=T_s^2\zeta ^4\sigma_x^4/\eta^2$, with $\eta$ in Remark~\ref{remark mehler}. Substituting both into \eqref{nisl} yields
\begin{align}
\text{NISL}\approx\eta^2\big(\text{NISL}_0+c/\text{SDR}\big),
\label{nisl_clip}
\end{align}
where $c=\sum_{n\neq0}\text{Var}[\mathcal{X}_{x\tilde{z}}+\mathcal{X}_{\tilde{z}x}](nT_s/N)/(T_s^2\sigma_x^2\sigma_z^2)$ does not depend on the constellation by Assumption~\ref{Assumption 3}. Second, by \eqref{interp}, $\text{NISL}_0=\text{NISL}_{0,4\text{-QAM}}+(\kappa-1)D$ with $D=\text{NISL}_{0,\text{Gauss}}-\text{NISL}_{0,4\text{-QAM}}>0$. Third, subtracting $\text{NISL}_0$ from \eqref{nisl_clip} and using $\eta^2/(1-\eta^2)=\text{SDR}^2/(1+2\,\text{SDR})$ gives
\begin{align}
\text{NISL}-\text{NISL}_0&\approx(1-\eta^2)\Big(\frac{c\,\text{SDR}}{1+2\,\text{SDR}}-\text{NISL}_0\Big)\notag\\
&=(1-\eta^2)(\kappa_p-\kappa)D,
\label{pivot}
\end{align}
where $\kappa_p=1+\big(c\,\text{SDR}/(1+2\,\text{SDR})-\text{NISL}_{0,4\text{-QAM}}\big)/D$ is the \textcolor{black}{pivot kurtosis, i.e., the} kurtosis at which clipping leaves the NISL unchanged. Consequently, clipping raises the sidelobes of constellations with $\kappa<\kappa_p$ and slightly lowers those of constellations with $\kappa>\kappa_p$. We determine $\kappa_p$ by simulation in Section~\ref{sec:sim}, which gives $\kappa_p\approx1.5$ for $\text{SDR}$ between $10$ and $18$~dB. Therefore, uniform $16$- and $64$-QAM are almost insensitive to clipping, sensing-oriented shaping towards $4$-QAM loses part of its gain, and the sensing performance of communication-oriented shaping ($\kappa>\kappa_p$) is not penalized further by clipping.
\end{remark}

\section{Simulation Results and Discussion}
\label{sec:sim}

\begin{figure*}[bp]
\centering
\subfloat[4-QAM ($\kappa=1$)]{\includegraphics[width=0.33\textwidth]{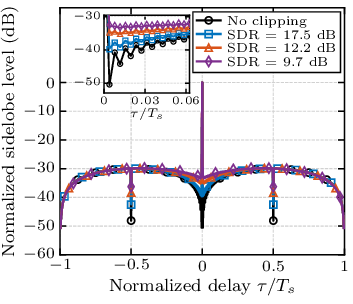}\label{fig:levels_4qam}}\hfill
\subfloat[64-QAM ($\kappa=1.38$)]{\includegraphics[width=0.33\textwidth]{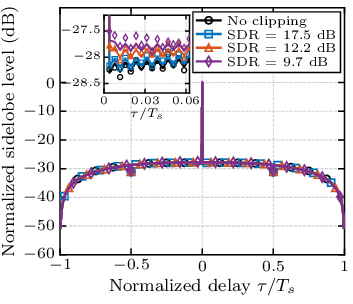}\label{fig:levels_64qam}}\hfill
\subfloat[Gaussian ($\kappa=2$)]{\includegraphics[width=0.33\textwidth]{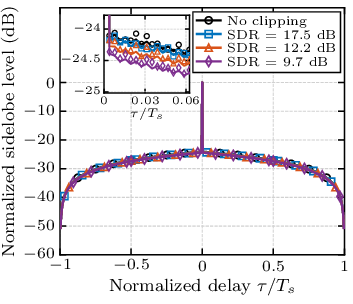}\label{fig:levels_gauss}}
\caption{Normalized mean squared AF of DCO-OFDM without clipping and at three clipping levels, evaluated at the delay bins $\tau=nT_s/N$.}
\label{fig:levels}
\end{figure*}

\begin{figure}[!t]
\centering
\includegraphics[width=0.4\textwidth]{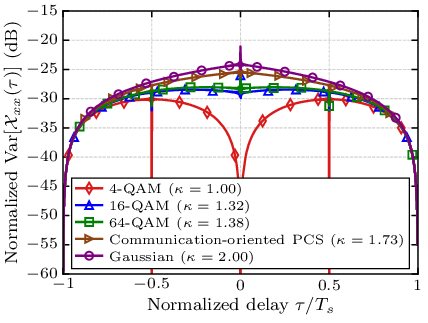}
\caption{Variance of $\mathcal{X}_{xx}(\tau)$ normalized by $\mathbb{E}[|\mathcal{X}_{xx}(0)|^2]$ without clipping, where the lines follow \eqref{interp} from the $4$-QAM and Gaussian curves.}
\label{fig:var_interp}
\end{figure}

\begin{figure*}[ht]
\centering
\subfloat[Weak target $4$ delay bins away]{\includegraphics[width=0.45\textwidth]{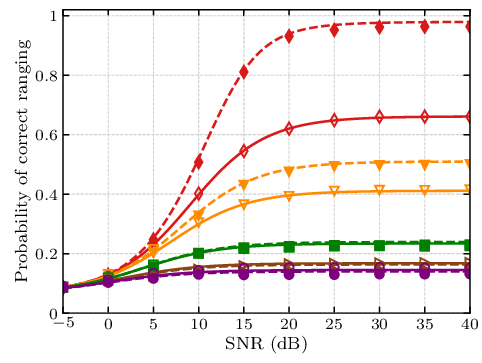}\label{fig:ranging_near}}\hfill
\subfloat[Weak target $100$ delay bins away]{\includegraphics[width=0.45\textwidth]{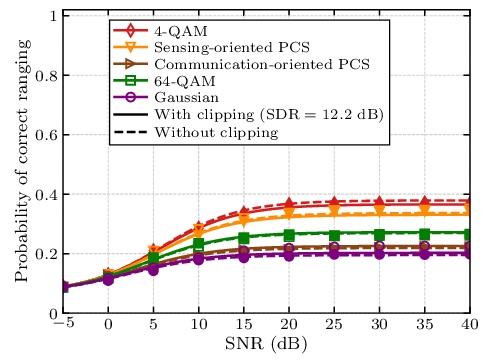}\label{fig:ranging_far}}
\caption{Probability of correct ranging of the weak target versus SNR, with $\rho=-25$~dB and $\text{SDR}=12.2$~dB.}
\label{fig:ranging}
\end{figure*}

\begin{figure}[!t]
\centering
\includegraphics[width=0.45\textwidth]{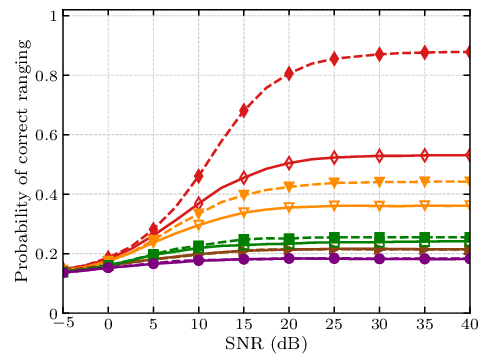}
\caption{Probability of correct ranging of an off-grid weak target $4$ delay bins away versus SNR with a Hann window, $\rho=-25$~dB and $\text{SDR}=12.2$~dB, obtained by simulation. The lines connect the simulated values, and the legend is as in Fig.~\ref{fig:ranging}.}
\label{fig:offgrid}
\end{figure}

In this section, the analysis is validated by Monte Carlo simulations. We consider $N=256$ subcarriers and a single OFDM symbol without a CP, as in \eqref{acf}, and the continuous-time waveform is emulated with an oversampling factor of $8$. The dynamic range of the optical source is $[I_{\text{min}},I_{\text{max}}]=[100,1000]$~mA and $I_{\text{DC}}=550$~mA, i.e., the clipping is symmetric with $\alpha=-\beta$. The clipping level is varied by scaling $x(t)$ such that $\sigma_x\in[150,500]$~mA, which corresponds to $\text{SDR}$ between $34.0$ and $8.9$~dB, and, unless otherwise stated, $\sigma_x=350$~mA, i.e., $\text{SDR}=12.2$~dB and $\zeta =0.80$. \textcolor{black}{Since \eqref{Rxx} and \eqref{varxx} are given for $\sigma_x^2=|\mathcal{A}|$, they are scaled by $\sigma_x^2/|\mathcal{A}|$ and its square, respectively.} Besides square $4$-, $16$- and $64$-QAM, we consider the Gaussian benchmark, i.e., complex Gaussian symbols with $\kappa=2$, and two probabilistically shaped versions of $64$-QAM with the same entropy of $5.5$~bits, referred to as the sensing-oriented PCS and the communication-oriented PCS. The former follows \cite{ShapingforISACwithRandomwaveforms}, where the probability of the $m$-th constellation point $\chi_m$ is $p_m\propto 2^{-\frac{1-\lambda}{\lambda}\left(|\chi_m|^2/\bar{E}-1\right)^2}$ with $\bar{E}$ the average energy of uniform $64$-QAM and $\lambda=0.144$. It concentrates the probability around the circle of energy $\bar{E}$ and thus approaches a constant-modulus constellation ($\kappa=1.11$). The latter follows the Maxwell--Boltzmann distribution $p_m\propto e^{-\nu|\chi_m|^2}$ \cite{Maxwell_boltzman}, with $\nu>0$ chosen for the same entropy, which approaches the Gaussian distribution ($\kappa=1.73$). The AF statistics are normalized to the main lobe and, except for Fig.~\ref{fig:var_interp}, evaluated at the delay bins $\tau=nT_s/N$, as in \eqref{nisl}. Except for Figs.~\ref{fig:ranging} and \ref{fig:offgrid}, receiver noise is not considered, and hence the results reflect the sidelobe-limited regime. Unless otherwise stated, lines denote the theoretical results and markers denote the Monte Carlo results, which are averaged over $2\times10^4$ OFDM symbols ($10^4$ for the NISL and Fig.~\ref{fig:offgrid}), where the clipped waveform is generated directly from the random symbols, i.e., without Assumption~\ref{Assumption 3}.

\begin{figure*}[!t]
\centering
\includegraphics[width=\textwidth, height = 7.2cm]{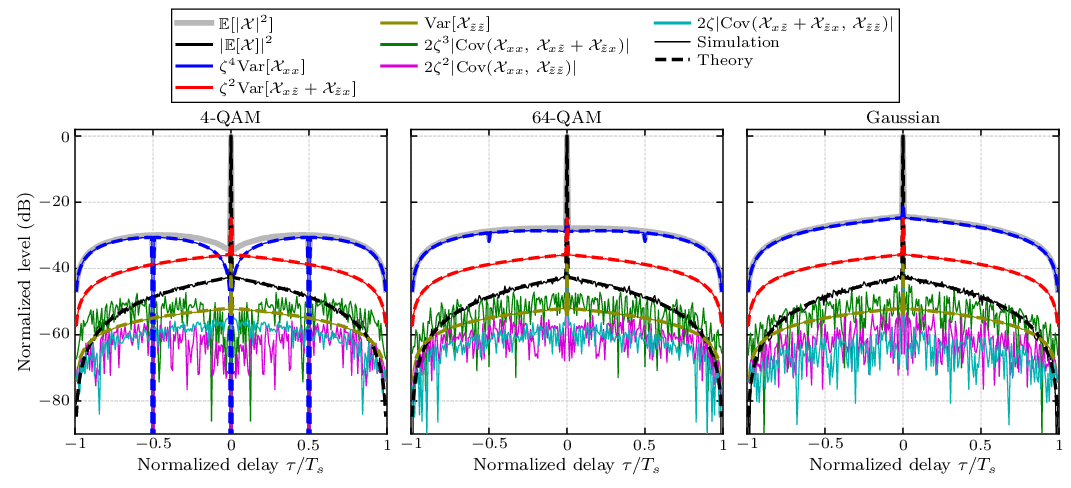}
\caption{Decomposition of the normalized mean squared AF at $\text{SDR}=12.2$~dB, evaluated at the even delay bins $\tau=2nT_s/N$.}
\label{fig:decomp}
\end{figure*}

Fig.~\ref{fig:levels} shows the normalized mean squared AF of $4$-QAM, $64$-QAM and the Gaussian benchmark without clipping and at three clipping levels. \textcolor{black}{The theoretical results obtained from \eqref{msq_approx}, with $\zeta=1$ and $\tilde{z}(t)=0$ in the unclipped case, agree with} the Monte Carlo results within $0.25$~dB at all delay bins, except the first sidelobe of $4$-QAM at $\text{SDR}=9.7$~dB, where the terms neglected in \eqref{msq_approx} cause a deviation of about $0.4$~dB. Away from the main lobe, the curves of each constellation almost coincide, since the \textcolor{black}{clipping floor} $\zeta ^2\text{Var}[\mathcal{X}_{x\tilde{z}}+\mathcal{X}_{\tilde{z}x}]$ is nearly independent of the delay and lies below the data-induced sidelobes. For $4$-QAM, however, $\text{Var}[\mathcal{X}_{xx}]$ vanishes at $\tau=0$ and $\tau=\pm T_s/2$ (Remark~\ref{remark deterministic}) and remains small around these delays, and hence the clipping floor dominates there. Consequently, clipping fills the notches at $\pm T_s/2$, from $-48.1$~dB without clipping to $-36.4$~dB at $\text{SDR}=9.7$~dB, and raises the sidelobes adjacent to the main lobe, as shown in the inset of Fig.~\ref{fig:levels}\subref{fig:levels_4qam}, e.g., the first sidelobe at $\tau=T_s/N$ increases from $-50.5$~dB to $-39.6$, $-34.9$ and $-32.9$~dB at $\text{SDR}=17.5$, $12.2$ and $9.7$~dB, respectively. In contrast, the near-in sidelobes of $64$-QAM increase by at most $0.6$~dB, since its data-induced sidelobes are well above the clipping floor, and those of the Gaussian benchmark even decrease by about $0.3$~dB, \textcolor{black}{since the contribution $\sigma_z^2$ of the clipping noise to the main lobe outweighs} the clipping floor. Therefore, $4$-QAM, which has the lowest data-induced sidelobes owing to $\kappa=1$, is the constellation most affected by clipping, and, since the raised floor is located close to the main lobe, its ability to distinguish closely spaced targets is limited, as shown in Fig.~\ref{fig:ranging}.

Fig.~\ref{fig:decomp} decomposes the normalized mean squared AF of $4$-QAM, $64$-QAM and the Gaussian benchmark at $\text{SDR}=12.2$~dB into the squared mean and the variance and covariance terms. The theoretical curves of $|\mathbb{E}[\mathcal{X}]|^2$, $\zeta ^4\text{Var}[\mathcal{X}_{xx}]$, $\zeta ^2\text{Var}[\mathcal{X}_{x\tilde{z}}+\mathcal{X}_{\tilde{z}x}]$ and $\text{Var}[\mathcal{X}_{\tilde{z}\tilde{z}}]$, given by Propositions~\ref{proposition 1} and \ref{proposition 3}, agree with the simulated ones for all three constellations, although Assumption~\ref{Assumption 3} holds exactly only for the Gaussian benchmark. The squared mean forms the main lobe. In the sidelobe region, it vanishes at the odd bins and is about $(2T_{\text{diff}}/T_s)^2/|\mathcal{A}|^2\approx-42$~dB at the even bins, since $R_{xx}(nT_s/N)/\sigma_x^2$ is either $0$ or $-2/|\mathcal{A}|$, which lies below the clipping floor. Without clipping, it is comparable to the very small variance of $4$-QAM at the first even bins and is therefore kept in \eqref{msq_approx}. The sidelobes are therefore formed by two terms. The clipping term $\zeta ^2\text{Var}[\mathcal{X}_{x\tilde{z}}+\mathcal{X}_{\tilde{z}x}]$ is identical for all constellations within $0.12$~dB, as predicted by Assumption~\ref{Assumption 3} (see Appendix~\ref{appendix nonGaussian}), and varies only between about $-36$ and $-39$~dB over $|\tau|\leq T_s/2$, i.e., it acts as an almost flat floor. The signal term $\zeta ^4\text{Var}[\mathcal{X}_{xx}]$ depends on the constellation through $\kappa$. For $64$-QAM and the Gaussian benchmark, it lies about $7$--$9$~dB and $11$~dB, respectively, above the clipping floor at all delays, and hence the total is determined by the signal term. For $4$-QAM, it vanishes at $\tau=0$ and $\tau=\pm T_s/2$, and hence the clipping floor takes over around these delays, which explains the filled notches and the raised near-in sidelobes in Fig.~\ref{fig:levels}\subref{fig:levels_4qam}. The remaining terms, i.e., $\text{Var}[\mathcal{X}_{\tilde{z}\tilde{z}}]$ and the three covariances, lie about $10$~dB or more below the clipping floor, and their sum remains on average more than $17$~dB below $\mathbb{E}[|\mathcal{X}|^2]$ in the sidelobe region. This confirms Remark~\ref{remark dominant}, i.e., the mean squared AF is accurately described by \eqref{msq_approx}.

\begin{figure}[t]
\subfloat[]{\includegraphics[width=0.5\columnwidth]{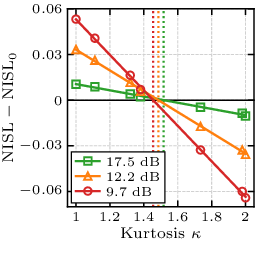}\label{fig:kp_fit}}\hfill
\subfloat[]{\includegraphics[width=0.5\columnwidth]{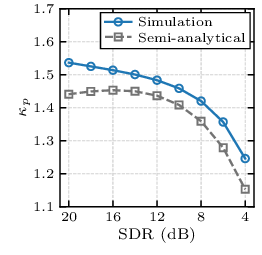}\label{fig:kp_sdr}}
\caption{(a) $\text{NISL}-\text{NISL}_0$ versus $\kappa$ at three clipping levels, where each marker corresponds to one constellation, the lines are linear fits and the dotted lines mark $\kappa_p$. (b) $\kappa_p$ versus SDR, obtained by simulation and by the semi-analytical expression in Remark~\ref{remark constellation}.}
\label{fig:kp}
\end{figure}

Fig.~\ref{fig:var_interp} verifies \eqref{interp} without clipping. The lines are computed only from the $4$-QAM and Gaussian curves and the kurtosis of each constellation, yet they agree with the simulation within $0.05$~dB on average for all constellations with independent in-phase and quadrature components, including the communication-oriented PCS. Hence, the AF variance of such constellations is fully determined by $\kappa$.

\begin{figure}[!h]
\centering
\includegraphics[width=0.45\textwidth]{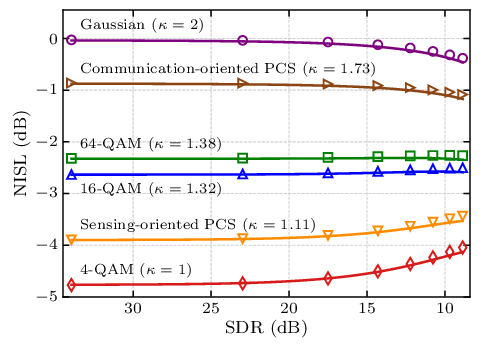}
\caption{NISL versus SDR for different constellations.}
\label{fig:nisl}
\end{figure}

Fig.~\ref{fig:kp} illustrates Remark~\ref{remark constellation}. In Fig.~\ref{fig:kp}\subref{fig:kp_fit}, each marker corresponds to one constellation, i.e., the six constellations above and a more strongly shaped \textcolor{black}{Maxwell--Boltzmann} \cite{Maxwell_boltzman} $64$-QAM with $\kappa=1.98$. For each SDR, the markers lie on a straight line, i.e., the change of the NISL caused by clipping is linear in $\kappa$, as predicted by \eqref{pivot}, even for the sensing-oriented PCS, whose in-phase and quadrature components are not independent. The slope of this line increases with the clipping level, since it is proportional to $1-\eta^2$, while its zero crossing $\kappa_p$ hardly changes, i.e., $\kappa_p=1.52$, $1.49$ and $1.46$ at $\text{SDR}=17.5$, $12.2$ and $9.7$~dB, respectively. Fig.~\ref{fig:kp}\subref{fig:kp_sdr} shows that $\kappa_p$ decreases slowly from $1.54$ to $1.46$ as the SDR decreases from $20$ to $10$~dB, and then more rapidly, reaching $1.25$ at $4$~dB. The expression of $\kappa_p$ in Remark~\ref{remark constellation}, in which $c$ is evaluated numerically, lies about $0.05$ to $0.1$ below the simulated values, owing to the terms neglected in \eqref{msq_approx}, but reproduces this behavior. Hence, for $\text{SDR}\geq10$~dB, $\kappa_p\approx1.5$, and clipping increases the NISL of $4$-QAM, the sensing-oriented PCS, $16$-QAM and $64$-QAM and decreases that of the communication-oriented PCS and the Gaussian benchmark. For lower SDR, $\kappa_p$ falls below the kurtosis of $64$-QAM and $16$-QAM at about $6$ and $5$~dB, respectively, and hence clipping also decreases their NISL. 


Fig.~\ref{fig:ranging} shows the probability of correct ranging of the weak target versus the SNR for $n_2=4$ and $n_2=100$, with the search windows $\mathcal{W}=\{2,\dots,16\}$ and $\mathcal{W}=\{94,\dots,108\}$ of $15$ delay bins each. The lines are obtained by modeling $\mathcal{Y}(nT_s/N)$, $n\in\mathcal{W}$, as independent Gaussian variables whose means and variances follow from Proposition~\ref{proposition 1}, \eqref{msq_approx} and \eqref{noise_mf}, whereas the markers are obtained from Monte Carlo simulations. The two differ by at most $0.03$. At low SNR, the noise dominates and all constellations approach the random-guess level of $1/15$. As the SNR increases, each curve saturates at a plateau set by the sidelobes of the strong echo, which cannot be lowered by a higher SNR, and the plateaus are ordered by kurtosis, from $4$-QAM to the Gaussian benchmark. When the weak target lies $4$ delay bins away from the strong one (Fig.~\ref{fig:ranging}\subref{fig:ranging_near}), $4$-QAM without clipping attains a probability of $0.98$, since its sidelobes adjacent to the main lobe are very low (see Fig.~\ref{fig:levels}\subref{fig:levels_4qam}). Clipping fills these sidelobes and lowers the plateau to $0.66$, which is reached at an SNR of about $20$~dB. The sensing-oriented PCS also degrades, from $0.51$ to $0.41$, whereas $64$-QAM, the communication-oriented PCS and the Gaussian benchmark are almost unaffected, in agreement with the pivot kurtosis of about $1.5$ in Remark~\ref{remark constellation}. When the weak target lies $100$ delay bins away (Fig.~\ref{fig:ranging}\subref{fig:ranging_far}), clipping has a negligible effect for all constellations, e.g., $0.38$ and $0.37$ for $4$-QAM without and with clipping, since the data-induced sidelobes there lie well above the clipping floor. Hence, clipping mainly impairs the separation of closely spaced targets, and only for constellations with low kurtosis.

In practice, the targets do not always lie on the delay grid. For fractional delays, the samples of the mean AF of the strong echo no longer fall on the zeros of $R_{xx}(\tau)$, and its deterministic sidelobes, e.g., about $-20$~dB at $3.5$ bins, mask the weak target for all constellations. With uniformly distributed fractional delays of both targets and the matched filter, the plateau of $4$-QAM falls to $0.50$ without and $0.42$ with clipping. Radar receivers therefore taper the spectrum of the reference by a window, which suppresses these deterministic sidelobes at the cost of a wider main lobe and a small SNR loss \cite{Harris_window, Braun_thesis}. Fig.~\ref{fig:offgrid} shows the probability of correct ranging for off-grid targets with a Hann window. An estimate is counted as correct if it falls in one of the two bins adjacent to the true delay, and the search window is shifted to $\mathcal{W}=\{3,\dots,17\}$ because of the wider main lobe, and hence the random-guess level becomes $2/15$. The deterministic sidelobes then lie largely below the clipping floor, and hence the effect of clipping reappears: the plateau of $4$-QAM drops from $0.88$ to $0.53$ and that of the sensing-oriented PCS from $0.44$ to $0.36$, whereas $64$-QAM, the communication-oriented PCS and the Gaussian benchmark are almost unaffected. For $n_2=100$, the plateau of $4$-QAM changes only from $0.33$ to $0.32$. Hence, the conclusions drawn from Fig.~\ref{fig:ranging} also hold for off-grid targets once the deterministic sidelobes are suppressed by a window.

Fig.~\ref{fig:nisl} shows the NISL versus the SDR. At high SDR, \textcolor{black}{where clipping is negligible}, the NISL increases with $\kappa$, from $-4.76$~dB for $4$-QAM to $-0.04$~dB for the Gaussian benchmark, in line with \eqref{interp}. As the SDR decreases, the NISL of the low-kurtosis constellations increases by $0.73$ and $0.46$~dB for $4$-QAM and the sensing-oriented PCS at $\text{SDR}=8.9$~dB, respectively, whereas that of the communication-oriented PCS and the Gaussian benchmark decreases by $0.22$ and $0.35$~dB, respectively. The NISL of $16$-QAM and $64$-QAM, whose kurtosis is close to $\kappa_p$, changes by less than $0.15$~dB. Hence, clipping reduces the differences among the constellations without reversing their order, and the change caused by clipping is much smaller than these differences. The theoretical results deviate from the simulated ones by at most $0.1$~dB. The SDR is restricted to values above about $9$~dB, since stronger clipping is of little practical interest for communication \cite{Dimitrov_clipping}.
\vspace{-0.05cm}
\section{Conclusion}
\label{sec:conclusion}
This paper has analyzed the mean squared AF of DCO-OFDM-based O-ISAC under double-sided clipping. 
Without clipping, the sidelobes of constellations with independent in-phase and quadrature components depend only on the kurtosis and are lowest for $4$-QAM. Clipping adds an almost flat \textcolor{black}{sidelobe floor, while the clipping noise also contributes to the main lobe. Hence, for SDRs between $10$ and $18$~dB, clipping raises} the NISL of constellations with a kurtosis below about $1.5$ and slightly lowers it otherwise. Therefore, $4$-QAM is the most affected constellation: at an SDR of $12.2$~dB and high SNR, the probability of correctly ranging a weak target four delay bins away from a strong one drops from $0.98$ to $0.66$ on the delay grid and from $0.88$ to $0.53$ off the grid with a Hann window, whereas well-separated targets are almost unaffected. For a complete framework toward OFDM waveform design in O-ISAC, future work will extend the analysis to layered asymmetrically clipped optical OFDM (LACO-OFDM), which includes ACO-OFDM as a special case and has a different sidelobe structure owing to its layering and clipping at zero. 

\appendices
\section{PROOF OF PROPOSITION 1}
\label{Proof of proposition 1}
Substituting \eqref{tdsignal} into \eqref{acf} and taking the expectation of the four terms separately, we have $\mathbb{E}[\mathcal{X}(\tau)] = \zeta ^2\mathbb{E}[\mathcal{X}_{xx}(\tau)] + \zeta \mathbb{E}[\mathcal{X}_{x\tilde{z}}(\tau)] + \zeta \mathbb{E}[\mathcal{X}_{\tilde{z}x}(\tau)] + \mathbb{E}[\mathcal{X}_{\tilde{z}\tilde{z}}(\tau)]$.

\subsection*{A. Expectation of $\mathcal{X}_{xx}(\tau)$}
As in \cite{Hylap}, expanding $x(t)x(t-\tau)=\sum_{k\in\mathcal{A}}\sum_{\ell\in\mathcal{A}}X_kX_\ell^*e^{j2\pi(k-\ell)\Delta ft}e^{j2\pi\ell\Delta f\tau}$ and taking the expectation, only the self-subcarrier terms ($\ell=k$) remain, which gives $\mathbb{E}[\mathcal{X}_{xx}(\tau)]=T_{\text{diff}}\sum_{k\in\mathcal{A}}e^{j2\pi k\Delta f\tau}=T_{\text{diff}}R_{xx}(\tau)$. Note that the cross-subcarrier terms also vanish for the dependent conjugate pairs $\ell=-k$, since $\mathbb{E}[X_kX_{-k}^*]=\mathbb{E}[X_k^2]=0$ by Assumption~\ref{Assumption 1}, although the independence argument does not apply to them.
\subsection*{B. Expectation of $\mathcal{X}_{x\tilde{z}}(\tau)$ and $\mathcal{X}_{\tilde{z}x}(\tau)$}
By the Bussgang theorem, $\mathbb{E}[x(t)z(t)]=0$, i.e., the signal and the clipping
distortion are uncorrelated at the same time instant. We now show that this holds
for any lag $\tau$. Letting $r=R_{xx}(\tau)$ and applying Price's theorem
\cite{Price1958} under Assumption~\ref{Assumption 3} to $\mathbb{E}[g(x(t))x(t-\tau)]$ yields
\begin{align}
\frac{\partial\mathbb{E}[g(x(t))x(t-\tau)]}{\partial r}
{\color{black}=\mathbb{E}[g'(x(t))]=Q(\alpha)-Q(\beta)=\zeta},
\end{align}
where $g'(x(t))=\mathbf{1}(\xi_{\text{bottom}}\le x(t)\le\xi_{\text{top}})$ and $\mathbf{1}(\cdot)$
is the indicator function. Since $\mathbb{E}[x(t)]=0$ by
\hyperref[Assumption 1]{Assumption~\ref*{Assumption 1}}, at $r=0$ the two variables
are independent and $\mathbb{E}[g(x(t))x(t-\tau)]=\mathbb{E}[g(x(t))]\mathbb{E}[x(t-\tau)]=0$.
Integrating from $0$ to $r$ gives $\mathbb{E}[g(x(t))x(t-\tau)]=\zeta r$.
Recalling $g(x(t))=\zeta x(t)+z(t)$ and $\mathbb{E}[x(t)x(t-\tau)]=r$, we obtain
$\mathbb{E}[z(t)x(t-\tau)]=\zeta r-\zeta r=0$ for any $\tau$, and hence, replacing $\tau$ by $-\tau$,
$\mathbb{E}[x(t)\tilde{z}(t-\tau)]=0$ since $\mu_z$ is a constant. Therefore,
\begin{align}
\mathbb{E}[\mathcal{X}_{x\tilde{z}}(\tau)]&=\int_{T_{\text{min}}}^{T_{\text{max}}}
\mathbb{E}[x(t)\tilde{z}(t-\tau)]dt=0,
\end{align}
and by the same argument with the roles of $t$ and $t-\tau$ exchanged,
$\mathbb{E}[\mathcal{X}_{\tilde{z}x}(\tau)]=0$.

\subsection*{C. Expectation of $\mathcal{X}_{\tilde{z}\tilde{z}}(\tau)$}
Expanding $\tilde{z}(t) = z(t)-\mu_z$ yields $\mathbb{E}[\tilde{z}(t)\tilde{z}(t-\tau)] = R_{zz}(\tau)-\mu_z^2$, where $R_{zz}(\tau)=\mathbb{E}[z(t)z(t-\tau)]$, hence $\mathbb{E}[\mathcal{X}_{\tilde{z}\tilde{z}}(\tau)] = (R_{zz}(\tau)-\mu_z^2)T_{\text{diff}}$. To compute $R_{zz}$, recall that $z(t)=g(x(t))-\zeta x(t)$, and hence, with $r=R_{xx}(\tau)$,
\begin{align}
{\color{black}R_{zz}(\tau)} = R_g(r) - \zeta ^2 r, \quad R_g(r) = \mathbb{E}[g(x(t))g(x(t-\tau))].
\end{align}
By Price's theorem \cite{Price1958}, as in \cite{FSO_DCO_YWEN}, and using $g''(x)=\delta(x-\xi_{\text{bottom}})-\delta(x-\xi_{\text{top}})$,
\begin{align}
&\frac{\partial^2 R_g(r)}{\partial r^2} = \mathbb{E}[g''(x(t))g''(x(t-\tau))]\notag\\
&= p_r(\xi_{\text{bottom}},\xi_{\text{bottom}}) - 2p_r(\xi_{\text{bottom}},\xi_{\text{top}})+ p_r(\xi_{\text{top}},\xi_{\text{top}}),
\end{align}
where $p_r(u,v)$ in \eqref{pq} is the joint PDF of $(x(t),x(t-\tau))$. Integrating twice from $0$ yields $R_g(r) = \mathcal{I}(r) + C_1 r + C_2$, with $\mathcal{I}(r) = \int_0^r (r-q)\frac{\partial^2 R_g(q)}{\partial q^2}dq$, which is \eqref{Ir}. The constants are fixed at $r=0$, where $x(t)$ and $x(t-\tau)$ are independent. First, $R_g(0)=(\mathbb{E}[g(x(t))])^2=\mu_z^2$ since $\mathbb{E}[x(t)]=0$, giving $C_2=\mu_z^2$. Second, by Price's theorem of order one, $\partial R_g(r)/\partial r=\mathbb{E}[g'(x(t))g'(x(t-\tau))]$, which at $r=0$ equals $(\mathbb{E}[g'(x(t))])^2=\zeta ^2$, giving $C_1=\zeta ^2$. Therefore, $\textcolor{black}{R_{zz}(\tau)}-\mu_z^2=R_g(r)-\zeta ^2r-\mu_z^2=\mathcal{I}(r)$. 
As a consistency check, $\mathcal{I}(\sigma_x^2)=\mathbb{E}[g^2(x)]-\zeta ^2\sigma_x^2-\mu_z^2=\sigma_z^2$, with $\mathbb{E}[g^2(x)]=\sigma_x^2[Q(\alpha)-Q(\beta)+\alpha\phi(\alpha)-\beta\phi(\beta)+\alpha^2(1-Q(\alpha))+\beta^2Q(\beta)]$ \cite{Dimitrov_clipping}. Combining A, B and C completes the proof.

\section{PROOF OF PROPOSITION 2}
\label{Proof of proposition 2}
\subsection*{A. Cov$(\mathcal{X}_{xx}, \mathcal{X}_{x\tilde{z}}+\mathcal{X}_{\tilde{z}x})$}
Since $R_{xx}(\cdot)$ is even, the change of variable $\Delta t\to-\Delta t$ shows that the two cross-terms have the same covariance with $\mathcal{X}_{xx}$, hence $\text{Cov}(\mathcal{X}_{xx}, \mathcal{X}_{x\tilde{z}}+\mathcal{X}_{\tilde{z}x}) = 2\,\text{Cov}(\mathcal{X}_{xx}, \mathcal{X}_{x\tilde{z}}) = 2\mathbb{E}[\mathcal{X}_{xx}\mathcal{X}_{x\tilde{z}}]$, where $\mathbb{E}[\mathcal{X}_{xx}\mathcal{X}_{x\tilde{z}}] = \iint \mathbb{E}[x_1x_2x_3\tilde{z}_4]\,dt_1dt_2$. Letting $(x_1,x_2,x_3,x_4)$ be jointly Gaussian and applying Stein's lemma \cite{stein_lemma} with respect to $x_1$ yields
\begin{align}
\mathbb{E}[x_1x_2x_3\tilde{z}_4] = R_{12}\mathbb{E}[x_3\tilde{z}_4] + R_{13}\mathbb{E}[x_2\tilde{z}_4] + R_{14}\mathbb{E}[x_2x_3\tilde{z}_4'],
\end{align}
where the first two terms vanish by Appendix A-B. Isolating $x_2$ in the last term and applying Stein's lemma again gives $\mathbb{E}[x_2x_3\tilde{z}_4'] = R_{23}\mathbb{E}[\tilde{z}_4'] + R_{24}\mathbb{E}[x_3\tilde{z}_4''] = R_{24}R_{34}\mathbb{E}[\tilde{z}_4''']$, since $\mathbb{E}[\tilde{z}_4']=0$ and $\mathbb{E}[x_3\tilde{z}_4''] = R_{34}\mathbb{E}[\tilde{z}_4''']$. Since $g''(x)=\delta(x-\xi_{\text{bottom}})-\delta(x-\xi_{\text{top}})$ and $x$ has the PDF $\phi(x/\sigma_x)/\sigma_x$, integration by parts yields
\begin{align}
\mathbb{E}[\tilde{z}'''] = \mathbb{E}[g'''] &= -\int g''(x)\frac{d}{dx}\frac{\phi(x/\sigma_x)}{\sigma_x}dx \notag\\ &= \frac{\alpha\phi(\alpha)-\beta\phi(\beta)}{\sigma_x^2}=\gamma_3,
\end{align}
and the general $\gamma_n$ in \eqref{gamma_n} follows in the same way from $\frac{d^m}{dx^m}\phi(x)=(-1)^m\text{He}_m(x)\phi(x)$.
Substituting and letting $\Delta t = t_1-t_2$, which produces the triangular weight $(T_{\text{diff}}-|\Delta t|)$, yields \eqref{cov1}.

\subsection*{B. Cov$(\mathcal{X}_{xx}, \mathcal{X}_{\tilde{z}\tilde{z}})$}
We have $\text{Cov}(\mathcal{X}_{xx}, \mathcal{X}_{\tilde{z}\tilde{z}}) = \iint (\mathbb{E}[x_1x_2\tilde{z}_3\tilde{z}_4] - \mathbb{E}[x_1x_2]\mathbb{E}[\tilde{z}_3\tilde{z}_4])dt_1dt_2$. Applying Stein's lemma twice with respect to $x_1$ and $x_2$ yields
\begin{align}
&\mathbb{E}[x_1x_2\tilde{z}_3\tilde{z}_4] = R_{12}\mathbb{E}[\tilde{z}_3\tilde{z}_4] + R_{13}R_{23}\mathbb{E}[\tilde{z}_3''\tilde{z}_4] \notag\\
& + (R_{13}R_{24}+R_{14}R_{23})\mathbb{E}[\tilde{z}_3'\tilde{z}_4'] + R_{14}R_{24}\mathbb{E}[\tilde{z}_3\tilde{z}_4''],
\end{align}
where the term $R_{12}\mathbb{E}[\tilde{z}_3\tilde{z}_4]$ cancels with $\mathbb{E}[\mathcal{X}_{xx}]\mathbb{E}[\mathcal{X}_{\tilde{z}\tilde{z}}]$ after integration. The term $\mathbb{E}[\tilde{z}_3\tilde{z}_4'']$ equals $\mathbb{E}[\tilde{z}_3''\tilde{z}_4]$ since the joint law of $(x_3,x_4)$ is exchangeable. Substituting $R_{13}=R_{xx}(\Delta t)$, $R_{23}=R_{xx}(\Delta t-\tau)$, $R_{14}=R_{xx}(\Delta t+\tau)$, $R_{24}=R_{xx}(\Delta t)$ and the triangular weight yields the second expression. The two remaining expectations only involve the pair $(x_3,x_4)$, whose covariance is $r=R_{34}=R_{xx}(\tau)$, and are calculated as follows. For $\mathbb{E}[\tilde{z}_3'\tilde{z}_4']$, applying Price's theorem of order one to $\mathbb{E}[\tilde{z}_3\tilde{z}_4]=\mathcal{I}(r)$ and differentiating \eqref{Ir} gives
\begin{align}
{\color{black}\mathbb{E}[\tilde{z}_3'\tilde{z}_4']=\mathcal{I}'(r)=\int_0^r\frac{\partial^2 R_g(q)}{\partial q^2}dq.}
\end{align}
For $\mathbb{E}[\tilde{z}_3''\tilde{z}_4]$, expanding $\tilde{z}_4 = g(x_4)-\zeta x_4-\mu_z$ and using Stein's lemma gives
\begin{align}
\mathbb{E}[\tilde{z}_3''\tilde{z}_4] &= \int g(v)p_r(\xi_{\text{bottom}},v)dv - \int g(v)p_r(\xi_{\text{top}},v)dv \notag\\
&\quad - \frac{\zeta r}{\sigma_x^2}(\alpha\phi(\alpha)-\beta\phi(\beta)) - \mu_z\frac{\phi(\alpha)-\phi(\beta)}{\sigma_x},
\end{align}
where, for $a\in\{\xi_{\text{bottom}},\xi_{\text{top}}\}$, $m_a = (r/\sigma_x^2)a$ and $\bar{\sigma}=\sqrt{\sigma_x^2-r^2/\sigma_x^2}$ are the conditional mean and standard deviation of $x_4$ given $x_3=a$, \textcolor{black}{and, with $\omega_{\text{b}}=(\xi_{\text{bottom}}-m_a)/\bar{\sigma}$ and $\omega_{\text{t}}=(\xi_{\text{top}}-m_a)/\bar{\sigma}$,}
\begin{align}
&{\color{black}\int g(v)p_r(a,v)dv = \frac{\phi(a/\sigma_x)}{\sigma_x}\Big[\xi_{\text{bottom}}\big(1-Q(\omega_{\text{b}})\big)}\notag\\
&{\color{black}\quad+m_a\big(Q(\omega_{\text{b}})-Q(\omega_{\text{t}})\big)+\bar{\sigma}\big(\phi(\omega_{\text{b}})-\phi(\omega_{\text{t}})\big)+\xi_{\text{top}}Q(\omega_{\text{t}})\Big].}
\end{align}

\textcolor{black}{Moreover, applying Mehler's expansion as in \eqref{mehler} to the $a$-th and $b$-th derivatives of $\tilde{z}(x)$ gives $\mathbb{E}[\tilde{z}_3^{(a)}\tilde{z}_4^{(b)}]=\sum_{n=0}^{\infty}\gamma_{n+a}\gamma_{n+b}r^n/n!$. Since $\gamma_0=\gamma_1=0$, the lowest-power terms of $\mathbb{E}[\tilde{z}_3'\tilde{z}_4']$ and $\mathbb{E}[\tilde{z}_3''\tilde{z}_4]$ are $r$ and $r^2$, respectively.}
\subsection*{C. Cov$(\mathcal{X}_{x\tilde{z}}+\mathcal{X}_{\tilde{z}x}, \mathcal{X}_{\tilde{z}\tilde{z}})$}
Since $\mathbb{E}[\mathcal{X}_{x\tilde{z}}]=\mathbb{E}[\mathcal{X}_{\tilde{z}x}]=0$, and by the same symmetry argument as in Part A the two cross-terms are equal, we have $\text{Cov}(\mathcal{X}_{x\tilde{z}}+\mathcal{X}_{\tilde{z}x}, \mathcal{X}_{\tilde{z}\tilde{z}}) = 2\mathbb{E}[\mathcal{X}_{x\tilde{z}}\mathcal{X}_{\tilde{z}\tilde{z}}] = 2\iint \mathbb{E}[x_1\tilde{z}_2\tilde{z}_3\tilde{z}_4]dt_1dt_2$. Applying Stein's lemma with respect to $x_1$ yields
\begin{align}
\mathbb{E}[x_1\tilde{z}_2\tilde{z}_3\tilde{z}_4] = R_{12}\mathbb{E}[\tilde{z}_2'\tilde{z}_3\tilde{z}_4] + R_{13}\mathbb{E}[\tilde{z}_2\tilde{z}_3'\tilde{z}_4] + R_{14}\mathbb{E}[\tilde{z}_2\tilde{z}_3\tilde{z}_4'],
\end{align}
with $R_{12}=R_{xx}(\tau)$, $R_{13}=R_{xx}(\Delta t)$, $R_{14}=R_{xx}(\Delta t+\tau)$. For the third-order moments, note that $\tilde{z}'(x)$ equals $1-\zeta $ for $\xi_{\text{bottom}}<x<\xi_{\text{top}}$ and $-\zeta $ otherwise, hence $\mathbb{E}[\tilde{z}'(x_i)\mid x_j=u, x_k=v] = \Pr(\xi_{\text{bottom}}<x_i<\xi_{\text{top}}\mid u,v) - \zeta $. With $(x_i,x_j,x_k)$ jointly Gaussian, the conditional distribution is $x_i \mid u,v \sim \mathcal{N}(m,\bar{\sigma}^2)$ with
\begin{align}
m &= \frac{(\sigma_x^2 R_{ij}-R_{ik}R_{jk})u + (\sigma_x^2 R_{ik}-R_{ij}R_{jk})v}{\sigma_x^4-R_{jk}^2},\\
\bar{\sigma}^2 &= \sigma_x^2 - \frac{\sigma_x^2(R_{ij}^2+R_{ik}^2)-2R_{ij}R_{ik}R_{jk}}{\sigma_x^4-R_{jk}^2},
\end{align}
\textcolor{black}{and hence $\Pr(\xi_{\text{bottom}}<x_i<\xi_{\text{top}}\mid u,v)=Q(\omega_{\text{b}})-Q(\omega_{\text{t}})$ with $\omega_{\text{b}}=(\xi_{\text{bottom}}-m)/\bar{\sigma}$ and $\omega_{\text{t}}=(\xi_{\text{top}}-m)/\bar{\sigma}$. Therefore,}
\begin{align}
&{\color{black}\mathbb{E}[\tilde{z}'(x_i)\tilde{z}(x_j)\tilde{z}(x_k)]}\notag\\
&{\color{black}{}= \iint \big(Q(\omega_{\text{b}})-Q(\omega_{\text{t}})-\zeta\big)\tilde{z}(u)\tilde{z}(v)p_{R_{jk}}(u,v)\,dudv,}
\end{align}
where the covariance triple $(R_{ij},R_{ik},R_{jk})$ is assigned as $(R_{xx}(\Delta t-\tau), R_{xx}(\Delta t), R_{xx}(\tau))$ for $\mathbb{E}[\tilde{z}_2'\tilde{z}_3\tilde{z}_4]$, $(R_{xx}(\Delta t-\tau), R_{xx}(\tau), R_{xx}(\Delta t))$ for $\mathbb{E}[\tilde{z}_2\tilde{z}_3'\tilde{z}_4]$, and $(R_{xx}(\Delta t), R_{xx}(\tau), R_{xx}(\Delta t-\tau))$ for $\mathbb{E}[\tilde{z}_2\tilde{z}_3\tilde{z}_4']$. We leave these double integrals in integral form, since expanding them into the three clipping segments as in Appendix B-B does not lead to a more compact expression. Substituting into the triangular-weight integral yields the third expression of Proposition 2, which completes the proof.
\section{PROOF OF PROPOSITION 3}
\label{Proof of proposition 3}

\subsection*{A. Var$[\mathcal{X}_{xx}]$}
As in \cite{Hylap}, we split $\mathcal{X}_{xx}(\tau)=\mathcal{X}_S+\mathcal{X}_C$ into the self-subcarrier part $\mathcal{X}_S=T_{\text{diff}}\sum_{k\in\mathcal{A}}|X_k|^2e^{j2\pi k\Delta f\tau}$ and the cross-subcarrier part $\mathcal{X}_C=\sum_{k\in\mathcal{A}}\sum_{\ell\neq k}X_kX_\ell^*W_{k,\ell}$, with $W_{k,\ell}=T_{\text{diff}}e^{j2\pi \ell\Delta f\tau}e^{j2\pi(k-\ell)\Delta fT_{\text{avg}}}\text{sinc}((k-\ell)\Delta fT_{\text{diff}})$\textcolor{black}{, where $T_{\text{avg}}=(T_{\text{max}}+T_{\text{min}})/2$ is the midpoint of the overlap interval}. Then, $\text{Cov}(\mathcal{X}_S,\mathcal{X}_C)=0$, and $\text{Var}[\mathcal{X}_S]$ gives the first term of \eqref{varxx}, as in \cite{Hylap}. The difference lies in
\begin{align}
\text{Var}[\mathcal{X}_C]=\sum_{k\in\mathcal{A}}\sum_{\substack{\ell\in\mathcal{A}\\ \ell\neq k}}\sum_{k'\in\mathcal{A}}\sum_{\substack{\ell'\in\mathcal{A}\\ \ell'\neq k'}}\mathbb{E}[X_kX_\ell^*X_{k'}^*X_{\ell'}]W_{k,\ell}W_{k',\ell'}^*.
\end{align}
By Assumptions~\ref{Assumption 1} and \ref{Assumption 2}, the expectation is non-zero for $(k',\ell')=(k,\ell)$ and $(k',\ell')=(-\ell,-k)$, which give the second term of \eqref{varxx} and, for $\ell=-k$, the contribution $\kappa|W_{k,-k}|^2$. However, for $\ell=-k$, the pairing $(k',\ell')=(\ell,k)$ also survives, since $X_{-k}^*=X_k$, and hence $\mathbb{E}[X_kX_{-k}^*X_{-k}^*X_k]=\mathbb{E}[X_k^4]=\mu_4$. This pairing is not considered in \cite{Hylap}. Using $W_{k,-k}W_{-k,k}^*=|W_{k,-k}|^2=T_{\text{diff}}^2\text{sinc}^2(2k\Delta fT_{\text{diff}})$, which follows from $2T_{\text{avg}}-\tau=T_s$ for all $\tau\in[-T_s,T_s]$, it adds $\mu_4T_{\text{diff}}^2\sum_{k\in\mathcal{A}}\text{sinc}^2(2k\Delta fT_{\text{diff}})$ to the last term, which yields the weight $\kappa+\mu_4$ in \eqref{varxx}. For square QAM, this weight equals $2(\kappa-1)$, e.g., $0$ instead of $1$ for $4$-QAM.

\subsection*{B. Var$[\mathcal{X}_{x\tilde{z}}+\mathcal{X}_{\tilde{z}x}]$}
Since $\mathbb{E}[\mathcal{X}_{x\tilde{z}}]=\mathbb{E}[\mathcal{X}_{\tilde{z}x}]=0$, and by the same symmetry argument as in Appendix B-A, we have
\begin{align}
\text{Var}[\mathcal{X}_{x\tilde{z}}+\mathcal{X}_{\tilde{z}x}]
&=2\mathbb{E}[\mathcal{X}_{x\tilde{z}}^2]+2\mathbb{E}[\mathcal{X}_{x\tilde{z}}\mathcal{X}_{\tilde{z}x}],
\end{align}
where $\mathbb{E}[\mathcal{X}_{x\tilde{z}}^2]=\iint\mathbb{E}[x_1x_3\tilde{z}_2\tilde{z}_4]dt_1dt_2$ and $\mathbb{E}[\mathcal{X}_{x\tilde{z}}\mathcal{X}_{\tilde{z}x}]=\iint\mathbb{E}[x_1x_4\tilde{z}_2\tilde{z}_3]dt_1dt_2$. Applying Stein's lemma \cite{stein_lemma} with respect to $x_1$ and then $x_3$ yields
\begin{align}
\mathbb{E}[x_1x_3\tilde{z}_2\tilde{z}_4]
&=R_{13}\mathbb{E}[\tilde{z}_2\tilde{z}_4]+(R_{12}R_{23}+R_{14}R_{34})\mathbb{E}[\tilde{z}_2''\tilde{z}_4] \notag\\
&\quad+(R_{12}R_{34}+R_{14}R_{23})\mathbb{E}[\tilde{z}_2'\tilde{z}_4'],
\end{align}
where $\mathbb{E}[\tilde{z}_2\tilde{z}_4'']=\mathbb{E}[\tilde{z}_2''\tilde{z}_4]$ since the joint law of $(x_2,x_4)$ is exchangeable. Similarly, isolating $x_1$ and then $x_4$ gives
\begin{align}
\mathbb{E}[x_1x_4\tilde{z}_2\tilde{z}_3]&=R_{14}\mathbb{E}[\tilde{z}_2\tilde{z}_3]+(R_{12}R_{24}+R_{13}R_{34})\mathbb{E}[\tilde{z}_2''\tilde{z}_3] \notag\\
&\quad+(R_{12}R_{34}+R_{13}R_{24})\mathbb{E}[\tilde{z}_2'\tilde{z}_3'].
\end{align}
Substituting $R_{12}=R_{34}=R_{xx}(\tau)$, $R_{13}=R_{24}=R_{xx}(\Delta t)$, $R_{14}=R_{xx}(\Delta t+\tau)$, $R_{23}=R_{xx}(\Delta t-\tau)$ and the triangular weight $(T_{\text{diff}}-|\Delta t|)$ yields the second expression of Proposition 3. Here $\mathbb{E}[\tilde{z}_2\tilde{z}_4]=\mathcal{I}(R_{xx}(\Delta t))$ and $\mathbb{E}[\tilde{z}_2\tilde{z}_3]=\mathcal{I}(R_{xx}(\Delta t-\tau))$, while the remaining moments are those calculated in Appendix B with $r=R_{xx}(\Delta t)$ for the pair $(x_2,x_4)$ and $r=R_{xx}(\Delta t-\tau)$ for the pair $(x_2,x_3)$.

\subsection*{C. Var$[\mathcal{X}_{\tilde{z}\tilde{z}}]$}
\textcolor{black}{Writing $\text{Var}[\mathcal{X}_{\tilde{z}\tilde{z}}]=\mathbb{E}[\mathcal{X}_{\tilde{z}\tilde{z}}^2]-(\mathbb{E}[\mathcal{X}_{\tilde{z}\tilde{z}}])^2$ as a double integral over $t_1$ and $t_2$ and using $\mathbb{E}[\mathcal{X}_{\tilde{z}\tilde{z}}]=T_{\text{diff}}\mathcal{I}(R_{xx}(\tau))$ from Appendix A-C yields \eqref{varzz}.} Since $\tilde{z}(t)$ is non-Gaussian, the fourth-order moment cannot be factorized as for Gaussian variables. Instead, conditioning on $(x_1,x_2,x_3)$ gives
\begin{align}
&\mathbb{E}[\tilde{z}_1\tilde{z}_2\tilde{z}_3\tilde{z}_4]=\iiint\tilde{z}(u)\tilde{z}(v)\tilde{z}(w)\notag\\&\mathbb{E}[\tilde{z}_4\mid x_1=u,x_2=v,x_3=w]p(u,v,w)dudvdw,
\end{align}
where $p(u,v,w)$ is the joint PDF of $(x_1,x_2,x_3)$. Because $x_1,x_2,x_3,x_4$ are jointly Gaussian, $x_4\mid x_1=u,x_2=v,x_3=w\sim\mathcal{N}(m,\bar{\sigma}^2)$ with
\begin{align}
m&=\mathbf{r}^T\mathbf{\Sigma}^{-1}[u,v,w]^T,\qquad \bar{\sigma}^2=\sigma_x^2-\mathbf{r}^T\mathbf{\Sigma}^{-1}\mathbf{r}, \\
\mathbf{\Sigma}&=\begin{bmatrix}\sigma_x^2&R_{12}&R_{13}\\R_{12}&\sigma_x^2&R_{23}\\R_{13}&R_{23}&\sigma_x^2\end{bmatrix},\qquad \mathbf{r}=\begin{bmatrix}R_{14}\\R_{24}\\R_{34}\end{bmatrix},
\end{align}
where $R_{12}=R_{34}=R_{xx}(\tau)$, $R_{13}=R_{24}=R_{xx}(\Delta t)$, $R_{14}=R_{xx}(\Delta t+\tau)$ and $R_{23}=R_{xx}(\Delta t-\tau)$. \textcolor{black}{By splitting the expectation of $g(x_4)$ over the three segments of \eqref{clipping function} as in Appendix B-B, we obtain}
\begin{align}
&{\color{black}\mathbb{E}[\tilde{z}_4\mid u,v,w]=\xi_{\text{bottom}}\big(1-Q(\omega_{\text{b}})\big)+m\big(Q(\omega_{\text{b}})-Q(\omega_{\text{t}})\big)}\notag\\
&{\color{black}\quad+\bar{\sigma}\big(\phi(\omega_{\text{b}})-\phi(\omega_{\text{t}})\big)+\xi_{\text{top}}Q(\omega_{\text{t}})-\zeta m-\mu_z,}
\end{align}
\textcolor{black}{where $\omega_{\text{b}}=(\xi_{\text{bottom}}-m)/\bar{\sigma}$ and $\omega_{\text{t}}=(\xi_{\text{top}}-m)/\bar{\sigma}$.}
Substituting into the triple integral gives $\mathbb{E}[\tilde{z}_1\tilde{z}_2\tilde{z}_3\tilde{z}_4]$, and hence the third expression of Proposition 3, which completes the proof. Note that, when $\tau=0$ or $\Delta t=0$, we have $x_1=x_2$ or $x_1=x_3$, and hence $\mathbf{\Sigma}$ is singular. In these cases, $\mathbb{E}[\tilde{z}_1\tilde{z}_2\tilde{z}_3\tilde{z}_4]=\mathbb{E}[\tilde{z}^2(x_i)\tilde{z}^2(x_j)]$, which is calculated by the double integral $\iint\tilde{z}^2(u)\tilde{z}^2(v)p_r(u,v)dudv$ with $r=R_{xx}(\Delta t)$ or $r=R_{xx}(\tau)$, respectively. Similarly, when $\Delta t=\mp\tau$, we have $x_4=x_1$ or $x_3=x_2$, and hence $\bar{\sigma}^2=0$ or $\mathbf{\Sigma}$ is singular, respectively. Since the integrand remains continuous in $\Delta t$, these points can be handled as limits.
\section{ACCURACY OF ASSUMPTION~\ref{Assumption 3}}
\label{appendix nonGaussian}
\textcolor{black}{For finite-alphabet constellations, $x(t)$ is not strictly Gaussian. We measure its deviation from a Gaussian process by the joint fourth-order cumulant of $x_a=x(u_a)$, $a=1,\dots,4$, defined as}
\begin{align}
&{\color{black}\mathcal{K}(u_1,u_2,u_3,u_4)=\mathbb{E}[x_1x_2x_3x_4]-\mathbb{E}[x_1x_2]\mathbb{E}[x_3x_4]}\notag\\
&{\color{black}\quad-\mathbb{E}[x_1x_3]\mathbb{E}[x_2x_4]-\mathbb{E}[x_1x_4]\mathbb{E}[x_2x_3],}
\label{cum_def}
\end{align}
\textcolor{black}{which is zero if $x(t)$ is Gaussian \cite{Mendel_HOS}. Since the third-order cumulants vanish by Assumption~\ref{Assumption 1}, \eqref{cum_def} is the main deviation.}

\begin{lemma}
\label{lemma 1}
Under Assumptions~\ref{Assumption 1} and \ref{Assumption 2}, the joint fourth-order cumulant of $x(u_1),\dots,x(u_4)$ is given by
\begin{align}
&\mathcal{K}(u_1,u_2,u_3,u_4)=(\kappa-2)\big[R_{xx}(u_1+u_2-u_3-u_4)\notag\\
&\quad+R_{xx}(u_1-u_2+u_3-u_4)+R_{xx}(u_1-u_2-u_3+u_4)\big]\notag\\
&\quad+\mu_4R_{xx}(u_1+u_2+u_3+u_4).
\label{cum4}
\end{align}
\end{lemma}
\begin{IEEEproof}
\textcolor{black}{By \eqref{xt}, $x(u)=\sum_{k\in\mathcal{A}^+}y_k(u)$ with $y_k(u)=X_ke^{j2\pi k\Delta fu}+X_k^*e^{-j2\pi k\Delta fu}$. Since $y_k(u)$ are independent over $k\in\mathcal{A}^+$, the cumulant of $x(u)$ is the sum of those of $y_k(u)$ \cite{Mendel_HOS}. For one subcarrier, let $y_a=y_k(u_a)$ and $\theta_a=2\pi k\Delta fu_a$. Among the $16$ terms of the product $y_1y_2y_3y_4$, only those with two $X_k$ and two $X_k^*$, whose expectation is $\kappa$, and those with four $X_k$ or four $X_k^*$, whose expectation is $\mu_4$, do not vanish by Assumption~\ref{Assumption 1}. Hence,}
\begin{align}
{\color{black}\mathbb{E}[y_1y_2y_3y_4]=2\kappa S+2\mu_4\cos(\theta_1+\theta_2+\theta_3+\theta_4),}
\end{align}
\textcolor{black}{where $S=\cos(\theta_1+\theta_2-\theta_3-\theta_4)+\cos(\theta_1-\theta_2+\theta_3-\theta_4)+\cos(\theta_1-\theta_2-\theta_3+\theta_4)$. Since $\mathbb{E}[y_ay_b]=2\cos(\theta_a-\theta_b)$, the last three terms in \eqref{cum_def} sum up to $-4S$, and the cumulant of one subcarrier is $2(\kappa-2)S+2\mu_4\cos(\theta_1+\theta_2+\theta_3+\theta_4)$. Summing over $k$ with $2\sum_{k\in\mathcal{A}^+}\cos(2\pi k\Delta fu)=R_{xx}(u)$ yields \eqref{cum4}.}
\end{IEEEproof}

\textcolor{black}{The weights $\kappa-2$ and $\mu_4$ are the fourth-order cumulants of the constellation \cite{Swami_cumulant}. From Lemma~\ref{lemma 1}, we have the following.}

\textcolor{black}{\emph{Mean of the AF:} Since $|R_{xx}(\cdot)|\leq\sigma_x^2=|\mathcal{A}|$, \eqref{cum4} gives $|\mathcal{K}|/\sigma_x^4\leq(3|\kappa-2|+|\mu_4|)/|\mathcal{A}|$. Hence, the joint distribution of a few samples of $x(t)$ is Gaussian up to $\mathcal{O}(1/N)$, and the error of the mean AF in Proposition~\ref{proposition 1} is of the same order.}

\textcolor{black}{\emph{Variance of $\mathcal{X}_{xx}$:} This variance is a double integral over $t_1$ and $t_2$ with $(u_1,u_2,u_3,u_4)=(t_1,t_1-\tau,t_2,t_2-\tau)$, for which the third term in \eqref{cum4} becomes $(\kappa-2)R_{xx}(0)=(\kappa-2)\sigma_x^2$. It does not decay with $\Delta t=t_1-t_2$, since the power $|X_k|^2$ of each subcarrier is the same at $t_1$ and $t_2$, whereas the Gaussian part is concentrated around $\Delta t=0$. After the integration, both parts are of the same order, and Assumption~\ref{Assumption 3} is therefore not used in \eqref{varxx}.}

\textcolor{black}{\emph{Clipping terms:} For the dominant clipping term $\zeta^2\text{Var}[\mathcal{X}_{x\tilde{z}}+\mathcal{X}_{\tilde{z}x}]$ in \eqref{msq_approx}, the first-order Edgeworth expansion \cite{McCullagh_tensor,Edgeworth} shows that $\mathcal{K}$ is multiplied by expectations that decay with $|\Delta t|$, since $\gamma_0=\gamma_1=0$ in \eqref{mehler}. Hence, in the sidelobe region, the error of Assumption~\ref{Assumption 3} in this term is only of relative order $1/N$, while the covariance terms are negligible (Remark~\ref{remark dominant}).}

\bibliographystyle{ieeetr}
\bibliography{references}

@misc{IMT-2030,
  author={{ITU-R}},
  title={Framework and Overall Objectives of the Future Development of {IMT} for 2030 and Beyond},
  howpublished={Recommendation ITU-R M.2160-0},
  month=nov, year={2023}}

@ARTICLE{Dimitrov_clipping,
  author={Dimitrov, Svilen and Sinanovic, Sinan and Haas, Harald},
  journal={IEEE Trans. Commun.},
  title={Clipping Noise in {OFDM}-Based Optical Wireless Communication Systems},
  year={2012},
  volume={60},
  number={4},
  pages={1072-1081},
  doi={10.1109/TCOMM.2012.022712.100493}}

@ARTICLE{ChenchenJSAC,
  author={Chu, Tiantian and others},
  journal={IEEE J. Sel. Areas Commun.},
  title={Revolutionizing {6G}: Experimental Validation of an Optical Integrated Communication, Sensing, and Power Transfer System},
  year={2026},
  volume={44},
  pages={689-701},
  doi={10.1109/JSAC.2025.3608091}}

@ARTICLE{YwenEADO,
  author={Wen, Yunfeng and Yang, Fang and Song, Jian and Han, Zhu},
  journal={IEEE Trans. Wireless Commun.},
  title={Optical Wireless Integrated Sensing and Communication Based on {EADO-OFDM}: A Flexible Resource Allocation Perspective},
  year={2025},
  volume={24},
  number={8},
  pages={6964-6979},
  doi={10.1109/TWC.2025.3557061}}

@ARTICLE{CP_OFDM_fanliu,
  author={Liu, Fan and others},
  journal={IEEE Trans. Inf. Theory},
  title={{CP-OFDM} Achieves the Lowest Average Ranging Sidelobe Under {QAM/PSK} Constellations},
  year={2025},
  volume={71},
  number={9},
  pages={6950-6967},
  doi={10.1109/TIT.2025.3591267}}

@ARTICLE{ReshapingISAC,
  author={Du, Zhen and others},
  journal={IEEE Trans. Signal Process.},
  title={Reshaping the {ISAC} Tradeoff Under {OFDM} Signaling: A Probabilistic Constellation Shaping Approach},
  year={2024},
  volume={72},
  pages={4782-4797},
  doi={10.1109/TSP.2024.3465499}}

@INPROCEEDINGS{Hylap,
  author={Nikolaidou, Dafni and others},
  booktitle={Proc. IEEE ICC Workshops},
  title={On the Performance Analysis of Optical Wireless Integrated Sensing and Communications},
  year={2026},
  pages={1-6},
  doi={10.1109/ICCWorkshops63917.2026.11586594}}

@ARTICLE{FSO_DCO_YWEN,
  author={Wen, Yunfeng and Yang, Fang and Song, Jian and Han, Zhu},
  journal={IEEE Internet Things J.},
  title={Free-Space Optical Integrated Sensing and Communication Based on {DCO-OFDM}: Performance Metrics and Resource Allocation},
  year={2025},
  volume={12},
  number={2},
  pages={2158-2173},
  doi={10.1109/JIOT.2024.3469279}}

@article{stein_lemma,
  author={Stein, Charles M.},
  journal={Ann. Statist.},
  title={Estimation of the Mean of a Multivariate Normal Distribution},
  year={1981},
  volume={9},
  number={6},
  pages={1135--1151}}

@ARTICLE{Mehler,
  author={Van Vleck, J. H. and Middleton, D.},
  journal={Proc. IEEE},
  title={The spectrum of clipped noise},
  year={1966},
  volume={54},
  number={1},
  pages={2-19},
  doi={10.1109/PROC.1966.4567}}

@book{McCullagh_tensor,
  author={McCullagh, P.},
  title={Tensor Methods in Statistics},
  series={Monographs on Statistics and Applied Probability},
  publisher={Chapman and Hall},
  address={London},
  year={1987}}

@article{Edgeworth,
  author={Blinnikov, S. and Moessner, R.},
  title={Expansions for nearly {Gaussian} distributions},
  journal={Astron. Astrophys. Suppl. Ser.},
  year={1998},
  volume={130},
  number={1},
  pages={193-205},
  doi={10.1051/aas:1998221}}

@ARTICLE{Mendel_HOS,
  author={Mendel, J. M.},
  journal={Proc. IEEE},
  title={Tutorial on higher-order statistics (spectra) in signal processing and system theory: Theoretical results and some applications},
  year={1991},
  volume={79},
  number={3},
  pages={278-305},
  doi={10.1109/5.75086}}

@ARTICLE{ShapingforISACwithRandomwaveforms,
  author={Yang, Xiaobo and others},
  journal={IEEE Trans. Wireless Commun.},
  title={Constellation Design for Integrated Sensing and Communication With Random Waveforms},
  year={2024},
  volume={23},
  number={11},
  pages={17415-17428},
  doi={10.1109/TWC.2024.3453407}}

@ARTICLE{Maxwell_boltzman,
  author={Gutema, Tilahun Zerihun and Haas, Harald and Popoola, Wasiu O.},
  journal={IEEE Open J. Commun. Soc.},
  title={On Symbol Error Performance of Probabilistic Shaping in Noise-Limited and Fading Channels},
  year={2023},
  volume={4},
  pages={1218-1228},
  doi={10.1109/OJCOMS.2023.3278972}}

@ARTICLE{ISAC_survey,
  author={Wei, Zhiqing and others},
  journal={IEEE Internet Things J.},
  title={Integrated Sensing and Communication Signals Toward {5G-A} and {6G}: A Survey},
  year={2023},
  volume={10},
  number={13},
  pages={11068-11092},
  doi={10.1109/JIOT.2023.3235618}}

@ARTICLE{Fanliu_survey,
  author={Liu, Fan and others},
  journal={IEEE J. Sel. Areas Commun.},
  title={Integrated Sensing and Communications: Toward Dual-Functional Wireless Networks for {6G} and Beyond},
  year={2022},
  volume={40},
  number={6},
  pages={1728-1767},
  doi={10.1109/JSAC.2022.3156632}}

@ARTICLE{OFDM_Banelli,
  author={Banelli, Paolo and others},
  journal={IEEE Signal Process. Mag.},
  title={Modulation Formats and Waveforms for {5G} Networks: Who Will Be the Heir of {OFDM}?: An Overview of Alternative Modulation Schemes for Improved Spectral Efficiency},
  year={2014},
  volume={31},
  number={6},
  pages={80-93},
  doi={10.1109/MSP.2014.2337391}}

@ARTICLE{ComparionOpticalOFDM,
  author={Dissanayake, Sarangi Devasmitha and Armstrong, Jean},
  journal={J. Lightw. Technol.},
  title={Comparison of {ACO-OFDM}, {DCO-OFDM} and {ADO-OFDM} in {IM/DD} Systems},
  year={2013},
  volume={31},
  number={7},
  pages={1063-1072},
  doi={10.1109/JLT.2013.2241731}}

@INPROCEEDINGS{WCNC_nam,
  author={Luong, Nam N. and Nguyen, Chuyen T. and Pham, Thanh V.},
  booktitle={Proc. IEEE WCNC},
  title={Performance Analysis of {NOMA}-Assisted Optical {OFDM} {ISAC} Systems with Clipping Distortion},
  year={2026},
  pages={1-6},
  doi={10.1109/WCNC65185.2026.11555373}}

@INPROCEEDINGS{FundamentalPerformanceLimits,
  author={Khorasgani, Alireza Ghazavi and Mirmohseni, Mahtab and Elzanaty, Ahmed},
  booktitle={Proc. IEEE Globecom Workshops},
  title={Optical {ISAC}: Fundamental Performance Limits and Transceiver Design},
  year={2024},
  pages={1-6},
  doi={10.1109/GCWkshp64532.2024.11101062}}

@INPROCEEDINGS{AFanalysisforOFDMradarsignal,
  author={Wang, Jun and Zhang, Bocheng and Lei, Peng},
  booktitle={Proc. CIE Int. Conf. Radar},
  title={Ambiguity function analysis for {OFDM} radar signals},
  year={2016},
  pages={1-5},
  doi={10.1109/RADAR.2016.8059592}}

@INPROCEEDINGS{AFanalysisofAFDMunderrandomISAC,
  author={Ni, Yuanhan and others},
  booktitle={Proc. IEEE ICC Workshops},
  title={Ambiguity Function Analyses of {AFDM} Under Random {ISAC} Signaling},
  year={2025},
  pages={596-601},
  doi={10.1109/ICCWorkshops67674.2025.11162169}}

@ARTICLE{AFDM_JSAC,
  author={Yin, Haoran and others},
  journal={IEEE J. Sel. Areas Commun.},
  title={Ambiguity Function Analysis of {AFDM} Signals for Integrated Sensing and Communications},
  year={2026},
  volume={44},
  pages={196-211},
  doi={10.1109/JSAC.2025.3611936}}

@ARTICLE{AFDM_pulse,
  author={Ni, Yuanhan and others},
  journal={IEEE Trans. Wireless Commun.}, 
  title={Ambiguity Function Analysis of {AFDM} Under Pulse-Shaped Random {ISAC} Signaling}, 
  year={2026},
  volume={25},
  number={},
  pages={13619-13635},
  doi={10.1109/TWC.2026.3670065}}

@ARTICLE{Swami_cumulant,
  author={Swami, A. and Sadler, B.M.},
  journal={IEEE Trans. Commun.}, 
  title={Hierarchical digital modulation classification using cumulants}, 
  year={2000},
  volume={48},
  number={3},
  pages={416-429},
  doi={10.1109/26.837045}}

@ARTICLE{Price1958,
  author={Price, R.},
  journal={IRE Trans. Inf. Theory}, 
  title={A useful theorem for nonlinear devices having {Gaussian} inputs}, 
  year={1958},
  volume={4},
  number={2},
  pages={69-72},
  doi={10.1109/TIT.1958.1057444}}

@TECHREPORT{Bussgang1952,
  author={Bussgang, Julian J.},
  title={Crosscorrelation Functions of Amplitude-Distorted {Gaussian} Signals},
  institution={Research Laboratory of Electronics, Massachusetts Institute of Technology},
  address={Cambridge, MA, USA},
  type={Tech. Rep.},
  number={216},
  month=mar,
  year={1952}}

@ARTICLE{Sturm_Wiesbeck,
  author={Sturm, Christian and Wiesbeck, Werner},
  journal={Proc. IEEE}, 
  title={Waveform Design and Signal Processing Aspects for Fusion of Wireless Communications and Radar Sensing}, 
  year={2011},
  volume={99},
  number={7},
  pages={1236-1259},
  doi={10.1109/JPROC.2011.2131110}}

@ARTICLE{Harris_window,
  author={Harris, F.J.},
  journal={Proc. IEEE}, 
  title={On the use of windows for harmonic analysis with the discrete {Fourier} transform}, 
  year={1978},
  volume={66},
  number={1},
  pages={51-83},
  doi={10.1109/PROC.1978.10837}}

@phdthesis{Braun_thesis,
    author       = {Braun, Klaus Martin},
    year         = {2014},
    title        = {OFDM Radar Algorithms in Mobile Communication Networks},
    school={Karlsruhe Institute of Technology},
    doi          = {10.5445/IR/1000038892},
    publisher    = {{Karlsruher Institut für Technologie (KIT)}},
    issn         = {1433-3821},
    series       = {Forschungsberichte aus dem Institut für Nachrichtentechnik des Karlsruher Instituts für Technologie},
    language     = {english},
    volume       = {31}
}
\vfill

\end{document}